\documentclass[aps,prd,superscriptaddress,nofootinbib,twocolumn,floatfix]{revtex4-2}

\usepackage{mathtools}
\usepackage{amsfonts}
\usepackage{amssymb}
\usepackage{mathrsfs}
\usepackage{dsfont}

\usepackage{bbm}
\usepackage{slashed}
\usepackage{amsmath}
\usepackage{bm}
\usepackage{tensor}

\usepackage{graphicx}
\usepackage{colortbl}
\usepackage{array}
\usepackage[dvipsnames]{xcolor}
\usepackage{multirow}

\usepackage{placeins}
\usepackage{booktabs}
\usepackage{subcaption}
\usepackage{makecell}
\usepackage{tabstackengine}

\usepackage{xspace}
\usepackage{siunitx}
\usepackage{hyperref}
\usepackage{orcidlink}
\usepackage[nameinlink]{cleveref}

\makeatletter
\AddToHook{cmd/appendix/before}{\def\cref@section@alias{appendix}}
\AddToHook{cmd/appendix/before}{\def\cref@subsection@alias{appendix}}
\AddToHook{cmd/appendix/before}{\def\cref@subsubsection@alias{appendix}}
\AddToHook{cmd/appendix/before}{\def\cref@paragraph@alias{appendix}}
\makeatother
\crefname{appendix}{Appendix}{Appendices}
\Crefname{appendix}{Appendix}{Appendices}

\usepackage{bookmark}

\usepackage{xifthen}
\usepackage{enumitem}
\usepackage{microtype}
\usepackage{physics}

\usepackage[utf8]{inputenc}

\setkeys{Gin}{width=0.48\textwidth}

\makeatletter
\newsavebox\myboxA
\newsavebox\myboxB
\newlength\mylenA

\newcommand*\xoverline[2][0.75]{%
  \sbox{\myboxA}{$\m@th#2$}%
  \setbox\myboxB\null
  \ht\myboxB=\ht\myboxA%
  \dp\myboxB=\dp\myboxA%
  \wd\myboxB=#1\wd\myboxA
  \sbox\myboxB{$\m@th\overline{\copy\myboxB}$}
  \setlength\mylenA{\the\wd\myboxA}
  \addtolength\mylenA{-\the\wd\myboxB}%
  \ifdim\wd\myboxB<\wd\myboxA%
  \rlap{\hskip 0.5\mylenA\usebox\myboxB}{\usebox\myboxA}%
  \else
  \hskip -0.5\mylenA\rlap{\usebox\myboxA}{\hskip 0.5\mylenA\usebox\myboxB}%
\fi}
\makeatother

\newcommand{\imag}{\text{i}}

\graphicspath{{./figures/}}

\newcommand{\gettitle}{Inhomogeneous phases and the moat regime of QCD:\texorpdfstring{\\}{} insights from the functional renormalisation group for the O(2) model}

\hypersetup{
  colorlinks,
  linkcolor={red!75!black},
  citecolor={blue!75!black},
  urlcolor={blue!75!black},
  pdftitle={\gettitle},
  pdfauthor={Kockler, Pawlowski, Skokov},
  pdfkeywords={functional renormalisation group, moat regime, inhomogeneous phases, phonons, quasi-long-range order, Lifshitz point},
  bookmarksopen=true,
  bookmarksopenlevel=2,
  bookmarksnumbered=true
}

\begin{document}
%
\setcounter{dbltopnumber}{3}
\renewcommand{\dbltopfraction}{0.9}
\renewcommand{\topfraction}{0.9}
\renewcommand{\bottomfraction}{0.6}
\renewcommand{\textfraction}{0.1}
\renewcommand{\dblfloatpagefraction}{0.8}
\setlength{\parskip}{0.6ex plus 0.2ex minus 0.1ex}
\let\OldParagraph\paragraph
\renewcommand{\paragraph}{\par\vspace{1ex plus 0.3ex minus 0.2ex}\OldParagraph}

\title{\gettitle}

\author{Konrad~Kockler\,\orcidlink{0009-0001-3897-9707}}
\affiliation{Institut f\"ur Theoretische Physik, Universit\"at Heidelberg, Philosophenweg 16, 69120
Heidelberg, Germany}

\author{Jan M.~Pawlowski\,\orcidlink{0000-0003-0003-7180}}
\affiliation{Institut f\"ur Theoretische Physik, Universit\"at Heidelberg, Philosophenweg 16, 69120
Heidelberg, Germany}
\affiliation{ExtreMe Matter Institute EMMI, GSI, Planckstr. 1, D-64291 Darmstadt, Germany}

\author{Vladimir V. Skokov\,\orcidlink{0000-0001-7619-1796}}
\affiliation{Department of Physics, North Carolina State University, Raleigh, NC 27695, USA}
\affiliation{ExtreMe Matter Institute EMMI, GSI, Planckstr. 1, D-64291 Darmstadt, Germany}

\begin{abstract}
	The $O(2)$ model with a higher-derivative kinetic term is the simplest field theory with a moat regime and a helical phase. The model serves as a prototype for the moat regime of QCD at large baryon density. We study it with the functional renormalisation group in arbitrary dimension $d$. Our truncation resolves the momentum and field dependence of the kinetic term around the moat, and keeps the phonon of the helix with its smectic dispersion $Bp_\parallel^2+Kp_\perp^4$ exactly gapless. In $d=3$, we find strong evidence for quasi-long-range order. Specifically, the helical condensate does not saturate but vanishes as a power of the infrared cutoff scale $k$, $\rho_0\propto k^{\eta}$, over more than a decade in $k$. The exponent $\eta$ agrees with the Caill\'e exponent $Q^2/(8\pi\sqrt{BK})$ of the phonon within a few percent. In turn, for $d>3$ the condensate saturates and the helix is long-range ordered. Away from the meeting point of the three phases, the disordered phase keeps its moat up to the transition into the helix, which is of first order, as predicted by Brazovskii. Importantly, for $d\leq4$ the moat closes before the meeting point, and a part of the disordered phase without a moat borders the helix. In $d=3$, the helix--homogeneous transition is of first order as well. Hence, the Lifshitz point of mean-field theory is replaced by a critical end point there, and for $3<d\leq4$ our data indicate the absence of a Lifshitz point as well. Only in $d=5$ do the helix, the homogeneous phase and the disordered phase with and without a moat meet in one point, as at a Lifshitz point.
\end{abstract}

\maketitle

\section{Introduction}
\label{sec:Intro}

The phase structure of QCD at large baryon chemical potential is one of the central open questions of strong-interaction physics. At small densities, chiral symmetry breaking is homogeneous. At larger densities, the competition between condensation energy and Fermi surface favours spatially varying condensates such as chiral density waves or chiral spirals, at least in effective models~\cite{Nakano:2004cd, Nickel:2009ke, Basar:2009fg, Kojo:2009ha, Carignano:2014jla, Braun:2015fva}, for a review see \cite{Buballa:2014tba}. In these models, the homogeneous critical end point is often replaced by, or lies close to, a Lifshitz point at which the disordered, homogeneous and inhomogeneous phases meet~\cite{Nickel:2009ke, Buballa:2014tba}.

A more general and more robust notion is that of a moat regime~\cite{Pisarski:2021qof}. In a moat regime, the static two-point function of the mesonic fluctuations takes its minimum at a non-vanishing spatial momentum, and the dispersion relation has the shape of a moat around $|\bm p| = p_{\min}$. In the simplest case, this minimum is generated by a negative coefficient $Z$ of $p^2$, stabilised by a quartic term. Then, the two-point function reads
\begin{align}
	\Gamma^{(2)}(p) = Z p^2 + \frac{p^4}{M^2} + m^2\,.
	\label{eq:MoatIntro}
\end{align}
Importantly, a moat does not require a modulated condensate. It can be present in the disordered phase, and inhomogeneous condensation is only one of its possible consequences. For example, it emerges from the analysis of the Lifshitz regime in \cite{Pisarski:2018bct, Pisarski:2019cvo, Pisarski:2020gkx}, where the fluctuations wash out the Lifshitz point of mean-field theory. Moreover, it is a persistent feature of systems with spatial modulations in condensed-matter physics~\cite{Nussinov:2024erh}. In QCD, a moat regime at large baryon density has first been found with the functional renormalisation group (fRG) in \cite{Fu:2019hdw}, for recent reviews see \cite{Dupuis:2020fhh, Fu:2022gou, Rennecke:2025bcw, Fischer:2026uni}. For QCD-related reviews of functional approaches (fRG and Dyson--Schwinger equations) see \cite{Berges:2000ew, Pawlowski:2005xe, Gies:2006wv, Rosten:2010vm, Braun:2011pp, Fischer:2018sdj, Fischer:2026vkc}. The real-time properties of the QCD moat regime have been computed in \cite{Fu:2024rto}. A first self-consistent study of the phase structure in the moat regime, including the instabilities towards inhomogeneous condensation, has been put forward in \cite{Pawlowski:2025jpg}. The moat regime and its instabilities have also been studied in low-energy effective theories and QCD-inspired models. The medium-induced mixing that underlies spatial modulations has been analysed in \cite{Haensch:2023sig}, and instabilities towards inhomogeneous condensation in a rainbow-ladder model of QCD in \cite{Motta:2023pks, Motta:2024agi, Motta:2024rvk}. Moreover, the renormalisation, phase structure and correlations of the moat regime at low energies have been studied in \cite{Rennecke:2025kub, Rennecke:2026ziy}.

As the soft modes sit at non-vanishing momentum, a moat leaves characteristic imprints in the observables of heavy-ion collisions. The respective signatures have first been worked out in \cite{Pisarski:2021qof}, see also \cite{Rennecke:2021ovl}. Specifically, particle spectra and two-particle correlations are enhanced at non-vanishing momentum. Further observables are particle interferometry~\cite{Rennecke:2023xhc, Fukushima:2023tpv} and dilepton production~\cite{Nussinov:2024erh}. These observables are candidate signals for the region of the QCD phase diagram that is probed at low collision energies.

At mean-field level, \labelcref{eq:MoatIntro} leads to the classic Lifshitz phase diagram~\cite{Hornreich:1975zz}: when $m^2$ is lowered, the disordered phase becomes unstable towards a modulated condensate with wave number $p_{\min}=Q$ for $Z<0$, and towards a homogeneous one for $Z>0$. Fluctuations change this picture qualitatively, and three effects are of particular importance.

First, a modulated condensate breaks translation and rotation invariance. Its Goldstone mode, the phonon, has the anisotropic dispersion $Bp_\parallel^2+Kp_\perp^4$ of a smectic liquid crystal~\cite{deGennesProst:1993, ChaikinLubensky:1995}, and in three dimensions its fluctuations grow logarithmically with the system size. This is the Landau--Peierls instability~\cite{Peierls:1935, Landau:1937, LandauLifshitz:SP1, ChaikinLubensky:1995}: the long-range order of a one-dimensional modulation with a single wave vector is destroyed and replaced by quasi-long-range order, with algebraically decaying correlations and the Caill\'e exponent~\cite{Caille:1972, Grinstein:1981, ChaikinLubensky:1995}. In QCD at finite temperature, the static fluctuations are three-dimensional. Hence, a chiral spiral is at best quasi-long-range ordered~\cite{Lee:2015bva, Hidaka:2015xza}, as is a pion condensate~\cite{Baym:1982ca}. It has been argued in \cite{Pisarski:2020dnx} that for $N>2$ thermal fluctuations even disorder a chiral spiral completely. The $N-2$ components perpendicular to the plane of the spiral are not rotated by it, and hence their static propagators have double poles on the whole sphere $|\bm p|=Q$. These modes are absent for $N=2$, the case studied here.

Second, close to the transition, the soft modes populate a whole sphere in momentum space. It has been shown in \cite{Brazovskii:1975} that this enhanced phase space keeps the gap of the disordered phase open and drives the transition into the modulated phase first order.

Third, at $Z=0$ the kinetic term starts at $p^4$. For a continuous symmetry, $N\geq2$, the Goldstone modes then disperse as $p^4$, and their fluctuations diverge for $d\leq4$. Hence, the lower critical dimension of the isotropic Lifshitz point with $N\geq2$ is $d_l=4$, and its upper critical dimension is $8$~\cite{Hornreich:1975zz, Grest:1978, Diehl:2002}. The critical behaviour at Lifshitz points has been studied with the fRG for isotropic Lifshitz points in \cite{Bonanno:2014yia, Zappala:2017vjf, Zappala:2018khg, Zappala:2019rhp, Defenu:2020fpt} and for $m$-axial ones in \cite{Essafi:2012hr}. The same power counting applies to a helix with a small wave number: for $Q\to0$ its phonon fluctuations grow as $Q^{d-4}$. Accordingly, for $d<4$ the helix cannot turn continuously into the homogeneous phase, and the helical phase is expected to be enclosed by first-order transitions on both sides, towards the disordered phase (Brazovskii) and towards the homogeneous phase. In the disordered phase, the $O(2)$ symmetry is unbroken, and we also refer to it as the symmetric phase. Only the transition between the disordered and the homogeneous phase can remain continuous. Then, the three phases meet at a critical end point~\cite{Barbosa:1992}, at which the line of continuous symmetric--homogeneous transitions terminates on the first-order line that encloses the helical phase. In turn, for $d>4$ the helix--homogeneous transition can be continuous, and the three phases can meet at a Lifshitz point. For $N=1$ there are no Goldstone modes, and the Lifshitz fixed point persists below $d=4$, down to $d_l\approx7/2$~\cite{Kockler:2026jaz}.

All three effects are beyond mean-field theory, and more generally beyond any approach that does not resolve the momentum dependence of the two-point function around the moat. Moreover, they depend on the dimension. The fRG can be formulated in arbitrary dimension, which allows us to follow the phase structure from $d=3$, below the lower critical dimension of the Lifshitz point, via the marginal case $d=4$ to $d=5$ above it.

In the present work, we study these questions in the simplest model that shows all three effects, the $O(2)$ model with the kinetic term~\labelcref{eq:MoatIntro}. For $N=2$, the modulated ground state is a helix of constant amplitude, which in the chiral context is a chiral spiral, $\sigma+\imag\pi_3\propto e^{\imag Qz}$, restricted to the $(\sigma,\pi_3)$ plane. We use the fRG, which gives us access to the full momentum dependence of the two-point function across the moat, for QCD-related reviews see \cite{Berges:2000ew, Pawlowski:2005xe, Gies:2006wv, Rosten:2010vm, Braun:2011pp, Fischer:2018sdj, Dupuis:2020fhh, Fu:2022gou, Rennecke:2025bcw, Fischer:2026uni, Fischer:2026vkc}. Within the fRG, quasi-long-range order shows up as a condensate that does not saturate but vanishes as a power of the RG-scale $k$, $\rho_0\propto k^\eta$. This is the same signature as that of the quasi-long-range order of the two-dimensional $O(2)$ model~\cite{Berezinskii:1970pzv, Berezinskii:1972fet, Grater:1994qx}.

Specifically, we analyse the phase structure of a theory with a moat regime in a non-perturbative continuum framework, starting from its microscopic action. The fRG studies of Lifshitz points cited above focus on the critical behaviour at the Lifshitz point. In contradistinction to them, we include the inhomogeneous phase itself. To this end, we develop an fRG truncation that resolves the momentum and field dependence of the kinetic term around the moat. It is augmented by a projection on the helical background that keeps the phonon exactly gapless. With this setup, we find strong evidence for the Landau--Peierls quasi-long-range order of a modulated phase, to the best of our knowledge for the first time within the fRG. In $d=3$, the helical condensate decreases as $\rho_0\propto k^\eta$ over more than a decade in $k$, and $\eta$ agrees with the Caill\'e exponent of the flowing elastic constants within a few percent. In turn, for $d>3$ the condensate saturates, as dictated by the phonon phase space.

Moreover, we compute the phase diagram in the plane of the ultraviolet (UV) parameters for $d=3$, $3.5$, $4$ and $5$. Away from the meeting point of the three phases, the disordered phase keeps its moat up to the helix, and this transition is of first order, as predicted by Brazovskii. Finally, we show that the Lifshitz point of mean-field theory does not survive in $d=3$, and our data indicate the same up to $d=4$. The argument rests on the moat line, on which the moat of the disordered phase closes. The moat cannot border the homogeneous phase across a continuous transition, and it can only reach the meeting point of the phases at a Lifshitz point. For $d\leq4$ the moat closes before it, and a part of the disordered phase without a moat borders the helix. In $d=3$ the meeting point is a critical end point, at which the continuous symmetric--homogeneous line terminates on the first-order line that encloses the helix. In $d=5$, in contrast, the moat reaches the meeting point, and the four regions meet in one point, as at a Lifshitz point.

This work is organised as follows: In \Cref{sec:Model}, we introduce the model and its mean-field phase diagram. In \Cref{sec:Phonons}, we show in general that a modulated ground state carries a phonon with smectic dispersion, and derive the resulting quasi-long-range order and its exponent. In \Cref{sec:PhononsExplicit}, we construct the phonon explicitly for the helix, using a rotated frame in which the helix is homogeneous. The Brazovskii mechanism is discussed in \Cref{sec:Brazovskii}. Our results are presented in \Cref{sec:Results}, and we conclude in \Cref{sec:Conclusions}. Technical details are deferred to the Appendices. The truncation and the regulator adapted to the moat are described in \Cref{app:Truncation}, and the flow equations in \Cref{app:FlowEquations}. The numerical methods required to follow the flow deep into the infrared (IR) in arbitrary dimension are described in \Cref{app:Numerics}. Finally, the systematics of the exponent are collected in \Cref{app:Systematics}.

\section{Model}
\label{sec:Model}

\begin{figure*}[t]
	\centering
	\begin{subfigure}[t]{0.48\textwidth}
		\centering
		\includegraphics[width=\textwidth]{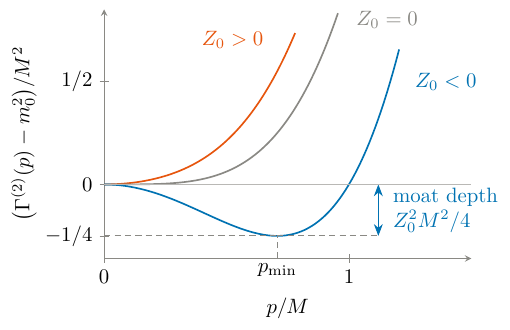}
		\caption{Inverse propagator of the disordered phase.}
		\label{fig:MeanFieldDispersion}
	\end{subfigure}
	\hfill
	\begin{subfigure}[t]{0.48\textwidth}
		\centering
		\includegraphics[width=\textwidth]{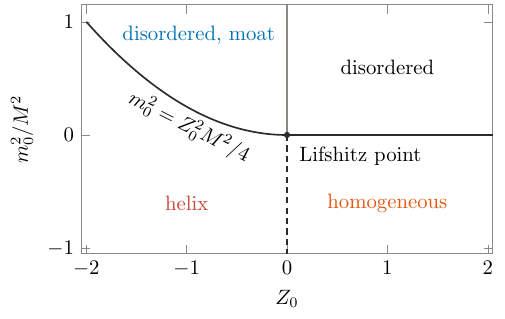}
		\caption{Mean-field phase diagram.}
		\label{fig:MeanFieldPhaseDiagram}
	\end{subfigure}
	\caption{Mean-field dispersion and phase diagram: (a) Inverse mean-field propagator of the disordered phase, $\Gamma^{(2)}_{\text{MF}}(p)-m_0^2 = Z_0p^2+p^4/M^2$. For $Z_0<0$ its minimum moves to the sphere $|\bm p| = p_{\min}$ (the moat) and lies $Z_0^2M^2/4$ below zero. (b) Mean-field phase diagram. The disordered phase becomes unstable where the bottom of the dispersion reaches zero: at $m_0^2 = Z_0^2M^2/4$ for $Z_0<0$ and at $m_0^2=0$ for $Z_0>0$. The two lines meet at the Lifshitz point. The dashed line separates helix and homogeneous phase. The grey line at $Z_0=0$ is the onset of the moat in the disordered phase, a crossover rather than a phase transition.\hspace*{\fill}}
	\label{fig:MeanField}
\end{figure*}

We study the $O(2)$ model in $d$ Euclidean dimensions with a higher-derivative kinetic term,
\begin{align}
	S[\phi] =&\, \int_x \bigg\{\frac{Z_0}{2}(\partial_\mu \phi_a)^2 + \frac{1}{2M^2}(\partial^2\phi_a)^2 \nonumber\\[1ex]
	&\hspace{2cm}+ m_0^2\, \rho + \frac{\lambda}{2}\,\rho^2 \bigg\},
	\label{eq:Action}
\end{align}
with
\begin{align}
	\int_x \equiv \int \mathrm{d}^dx\,,\qquad \rho = \frac{\phi_a\phi_a}{2}\,,\qquad a = 1,2\,.
	\label{eq:Rho}
\end{align}
The mass scale $M$ of the higher-derivative term sets the units, as in \cite{Pisarski:2020dnx}. Note that $M$ is a parameter of the model and not the UV cutoff of the flow, which starts at $k_{\rm UV}=10M$, see \Cref{app:Numerics}. Our main interest is in $d=3$. We also consider non-integer dimensions $3<d\leq4$, see \Cref{sec:Dimension}, and $d=5$, where the Lifshitz point lies above its lower critical dimension, see \Cref{sec:EndPoint}. In the disordered phase, the mean-field inverse propagator reads
\begin{align}
	\Gamma^{(2)}_{\text{MF}}(p) = Z_0\, p^2 + \frac{p^4}{M^2} + m_0^2\,.
	\label{eq:Gamma2MF}
\end{align}
For $Z_0 < 0$ it develops a moat, as its minimum is located at a non-vanishing momentum,
\begin{align}
	p_{\min}^2 = -\frac{Z_0M^2}{2}\,,\qquad \Gamma^{(2)}_{\text{MF}}(p_{\min}) = m_0^2 - \frac{Z_0^2M^2}{4}\,.
	\label{eq:MoatMF}
\end{align}
Accordingly, at mean-field level the disordered phase becomes unstable at $m_0^2 = Z_0^2M^2/4$ towards a modulated condensate with wave vector $|\bm Q| = p_{\min}$ for $Z_0<0$, and at $m_0^2 = 0$ towards a homogeneous condensate for $Z_0 > 0$. The two lines meet at the Lifshitz point $(Z_0, m_0^2) = (0,0)$. Hence, the mean-field phase diagram in the $(Z_0, m_0^2)$ plane, see \Cref{fig:MeanField}, has three phases, namely a disordered phase with $\rho_0 = 0$, a homogeneously ordered phase with $\rho_0\neq 0$ and $Q=0$, and an inhomogeneous phase with $\rho_0\neq0$ and $Q\neq0$. For $N=2$, the helix with its constant $\rho$ is favoured over the homogeneous condensate for all $Z_0<0$. Moreover, the line $Z_0=0$ divides the disordered phase into a region with and a region without a moat. Note that this line is not a phase transition, as the condensate vanishes on both sides, and only the minimum of $\Gamma^{(2)}(p)$ moves continuously away from $p=0$. It rather marks a crossover within the disordered phase, the onset of the moat regime.

Beyond mean-field theory, the phonon fluctuations of the modulated phase destroy its long-range order in $d=3$ and leave quasi-long-range order (QLRO), see \Cref{sec:Phonons}. We emphasise that the Landau--Peierls argument holds for single-$Q$ order in the isotropic continuum, and it may not apply to patterns modulated in several directions or in the presence of lattice anisotropy~\cite{Caille:1972, Grinstein:1981, ChaikinLubensky:1995}. The Brazovskii mechanism for the transition into the modulated phase is discussed in \Cref{sec:Brazovskii}.

\section{Phonons and phonon dispersion}
\label{sec:Phonons}

In this Section, we discuss the spontaneous breaking of translation and rotation invariance by a modulated ground state. As for any continuous symmetry, the breaking leads to a gapless Goldstone mode, the phonon. Its dispersion, however, is peculiar, as it is quadratic in the momentum along the modulation and quartic in the momenta perpendicular to it. These properties are standard in the theory of smectic liquid crystals and other modulated phases~\cite{deGennesProst:1993, ChaikinLubensky:1995}, and they have been worked out for pion condensates in \cite{Baym:1982ca} and for spatially modulated chiral condensates in \cite{Lee:2015bva, Hidaka:2015xza}. Here, we review them for a general scalar theory in terms of the effective action, which is the form in which they enter our fRG analysis. The phonon of the helix in the $O(2)$ model is constructed explicitly in \Cref{sec:PhononsExplicit}.

\subsection{Broken translation invariance and emergent phonons}
\label{sec:PhononsGeneral}

To begin with, we define translations by
\begin{align}
	[T_a \phi](\bm{x}) = \phi(\bm{x}+\bm{a})\,,
	\label{eq:Translation}
\end{align}
with $\bm a$ a spatial vector, so that
\begin{align}
	\left.\partial_{a_\mu} [T_a \phi](\bm{x})\right|_{\bm{a}=0} = \partial_\mu\phi(\bm{x})\,.
	\label{eq:TranslationGenerator}
\end{align}
We take the classical action, and consequently the effective action, to be translation invariant,
\begin{align}
	\Gamma[T_a\phi] = \Gamma[\phi]\,.
	\label{eq:TranslationInvariance}
\end{align}
Now consider a solution of the equation of motion,
\begin{align}
	\left.\frac{\delta \Gamma[\phi]}{\delta \phi(\bm{x})}\right|_{\phi=\phi_0} = 0\,,
	\label{eq:EoM}
\end{align}
that is not homogeneous, $T_a \phi_0\neq\phi_0$. We choose $\vu*{e}_z \parallel \bm a$, and hence $\partial_z\phi_0(\bm{x})\neq0$. By translation invariance, every shifted configuration $T_a\phi_0$ also solves the equation of motion. Taking the derivative with respect to $a_z$ at $\bm a=0$, we arrive at
\begin{align}
	0 =&\, \partial_{a_z}\left[\left.\frac{\delta \Gamma[\phi]}{\delta \phi(\bm{x})}\right|_{\phi=T_a\phi_0}\right]\nonumber\\[1ex]
	=&\, \int_y \Gamma^{(2)}[\phi_0](\bm{x},\bm{y})\,\partial_z\phi_0(\bm{y})\,.
	\label{eq:MasslessState}
\end{align}
Hence, $\partial_z\phi_0$ is an eigenvector of $\Gamma^{(2)}[\phi_0]$ with eigenvalue zero, and the spontaneous breaking of translation invariance produces a gapless mode. This is the standard Goldstone construction~\cite{Goldstone:1961eq, Goldstone:1962es}, and it holds for any symmetry operation, not only for translations.

In general, the zero mode $\partial_z\phi_0$ extends over the whole system. Like the constant Goldstone mode of a homogeneous condensate, it is not square integrable in infinite volume. It is rather the zero-momentum member of a family of fluctuations with small momentum $\bm p$, $\delta\phi(\bm{x})\propto\partial_z\phi_0(\bm{x})\,e^{\imag\bm p\cdot\bm{x}}$, whose energy vanishes for $\bm p\to0$. These long-wavelength modulations of the background are the phonons, and their dispersion is derived in \Cref{sec:Dispersion}.

\subsection{The displacement field}
\label{sec:Displacement}

We now construct the gapless mode as a field that describes local displacements of the background. For the sake of simplicity, we restrict ourselves to one-dimensional, periodic modulations,
\begin{align}
	\partial_x\phi_0 =&\, \partial_y \phi_0 = 0\,,\qquad \partial_z \phi_0\neq 0\,,\nonumber\\[1ex]
	\phi_0(\bm{x} + (2\pi/Q)\vu*{e}_z) =&\, \phi_0(\bm{x})\,,
	\label{eq:PeriodicBackground}
\end{align}
with the wave vector $Q\vu*{e}_z$. The discussion generalises straightforwardly to multi-dimensional patterns. Close to the background, we parametrise the field as
\begin{align}
	\phi(\bm{x}) = \phi_0(\bm{x} + u(\bm{x})\vu*{e}_z) + \chi(\bm{x})\,,
	\label{eq:UChi}
\end{align}
with the new field variables $(u,\chi)$. For the decomposition to be unique, $\chi$ must not contain fluctuations that can be expressed by $u$. Accordingly, we restrict the Fourier modes of $u$ to $|q_z|\leq Q/2$ and demand
\begin{align}
	\int_x e^{-\imag \bm{q}\cdot\bm{x}}\,\partial_z\phi_0(\bm{x})\,\chi(\bm{x}) = 0\qquad \forall\, |q_z|\leq Q/2\,.
	\label{eq:Constraint}
\end{align}
The condition~\labelcref{eq:Constraint} has a simple meaning. To linear order, a displacement changes the field by $\delta\phi=u\,\partial_z\phi_0$, and the fluctuations generated by $u$ are spanned by $\partial_z\phi_0(\bm{x})\,e^{\imag\bm{q}\cdot\bm{x}}$ with $|q_z|\leq Q/2$. \Cref{eq:Constraint} states that $\chi$ is orthogonal to all of them. Accordingly, every fluctuation that can be described as a local displacement of the background is assigned to $u$, and only the remainder to $\chi$. Put differently, for a given $\phi$ the displacement $u$ minimises the norm of $\chi$, and $\phi_0(\bm{x}+u(\bm{x})\vu*{e}_z)$ is the displaced background closest to $\phi$. For a wave-like background, $u$ describes local shifts and bends of the wave fronts, while $\chi$ describes changes of the wave form.

The two-point function in the new variables follows from that of $\phi$, and we are led to
\begin{align}
	\Gamma^{(2)}_{uu}(\bm{x}, \bm{y}) =&\, \partial_z\phi_0(\bm{x})\,\Gamma^{(2)}_{\phi\phi}(\bm{x}, \bm{y})\,\partial_z\phi_0(\bm{y})\,,\nonumber\\[1ex]
	\Gamma^{(2)}_{uu}(p=0) =&\, \int_{x}\partial_z\phi_0(\bm{x})\int_y\Gamma^{(2)}_{\phi\phi}(\bm{x}, \bm{y})\,\partial_z\phi_0(\bm{y})\nonumber\\[1ex]
	=&\, 0\,,
	\label{eq:Gamma2uu}
\end{align}
where we have used \labelcref{eq:MasslessState}. In the same way, $\Gamma^{(2)}_{u\chi}(p=0) = 0$, and $\Gamma^{(2)}_{\chi\chi}(p=0)$ is $\Gamma^{(2)}_{\phi\phi}(p=0)$ restricted to the subspace orthogonal to $\partial_z\phi_0$. Hence, $u$ is the gapless phonon, the Goldstone mode of the spontaneously broken translation invariance. It does not mix with $\chi$ at $p=0$, and if the zero mode is non-degenerate, $\chi$ is gapped and decouples at small momenta. This completes the construction of the displacement field.

\subsection{Phonon dispersion}
\label{sec:Dispersion}

We proceed with the derivation of the phonon dispersion. A one-dimensional modulation is characterised by its wave vector $\bm Q = Q\vu*{e}_z$, its amplitude $\Phi$ and its shape function $f$,
\begin{align}
	\phi_0(\bm{x}) = \Phi\, f(\bm{Q}\cdot\bm{x})\,,
	\label{eq:Modulation}
\end{align}
with $\Phi$ and $Q$ at a stationary point of the effective action,
\begin{align}
	\Phi\partial_\Phi \Gamma[\phi_0] = Q\partial_Q\Gamma[\phi_0] = 0\,.
	\label{eq:EoMPhonon}
\end{align}
The gradient expansion of the effective action of $u$ reads
\begin{align}
	\Gamma[u] = \int_x \frac{1}{2}\Big[&B(\partial_zu)^2 + B_\perp (\nabla_\perp u)^2\nonumber\\[1ex]
	&+ K (\nabla_\perp^2 u)^2 + \cdots\Big] + \mathcal{O}(u^3)\,,
	\label{eq:GammaU}
\end{align}
where $\nabla_\perp$ is the gradient perpendicular to $\bm Q$. Rotation invariance enforces $B_\perp = 0$, as in smectic liquid crystals~\cite{deGennesProst:1993, ChaikinLubensky:1995}: a uniform transverse gradient of $u$ only rotates the wave vector, and a rotated modulation is again a ground state. To see this, we consider $u(\bm{x}) = \alpha x$ with small $\alpha$, for which
\begin{align}
	\frac{\Gamma[u = \alpha x]}{\mathcal{V}} = B_\perp \frac{\alpha^2}{2} + \mathcal{O}(\alpha^4)\,,
	\label{eq:GammaTilt}
\end{align}
where $\mathcal{V}$ is the volume. This configuration is the same modulation with the wave vector $\bm{Q}'$,
\begin{align}
	\phi_0(\bm{x} + \alpha x\vu*{e}_z) =&\, \Phi f\big(\bm{Q}'\cdot\bm{x}\big),\qquad \bm{Q}' = Q(\vu*{e}_z + \alpha \vu*{e}_x)\,,\nonumber\\[1ex]
	|\bm{Q}'| =&\, \sqrt{1+\alpha^2}\,Q\approx(1+\alpha^2/2)\,Q\,,
	\label{eq:RotatedQ}
\end{align}
that is, it is rotated and has a wave number larger by $\alpha^2Q/2$. The effective action only depends on the modulus of the wave vector, and hence
\begin{align}
	\frac{\Gamma[\phi_0(\bm{x}+\alpha x \vu*{e}_z)]}{\mathcal{V}} =&\, \frac{\Gamma[\phi_0]}{\mathcal{V}} + \frac{Q\partial_Q\Gamma[\phi_0]}{\mathcal{V}}\frac{\alpha^2}{2}\nonumber\\[1ex]
	&\hspace{1cm}+ \mathcal{O}(\alpha^4)\,.
	\label{eq:GammaRotated}
\end{align}
Comparing the coefficients of $\alpha^2$ and using the equation of motion for $Q$,~\labelcref{eq:EoMPhonon}, we arrive at
\begin{align}
	B_\perp = \frac{Q\partial_Q\Gamma[\phi_0]}{\mathcal{V}} = 0\,.
	\label{eq:WardPerp}
\end{align}
Accordingly, the leading transverse term is the bending energy $K(\nabla_\perp^2u)^2$. A longitudinal gradient $u(\bm{x}) = \epsilon z$, in contrast, changes the wave vector to $(1+\epsilon)\bm Q$ already at first order in $\epsilon$, and the same argument leads us to
\begin{align}
	B = \frac{Q^2\partial_Q^2 \Gamma[\phi_0]}{\mathcal{V}}\,,
	\label{eq:Ward}
\end{align}
where the derivative is taken along the minimum in $\Phi$ at fixed $Q$. The term linear in $\epsilon$ vanishes by the equation of motion for $Q$. In summary, the phonon dispersion reads
\begin{align}
	E_u(p) = B p_z^2 + K p_\perp^4 + \mathcal{O}\big(p_z^4,\,p_z^2p_\perp^2,\,p_\perp^6\big),
	\label{eq:PhononDispersion}
\end{align}
which is the elasticity of a smectic liquid crystal~\cite{deGennesProst:1993, ChaikinLubensky:1995}. Importantly, only translation and rotation invariance and the stationarity in $Q$ enter the derivation. Hence, \labelcref{eq:WardPerp,eq:Ward,eq:PhononDispersion} hold for the full effective action and in any truncation that respects both symmetries. For multi-dimensional patterns with wave vectors $\{\bm{Q}_1,\bm{Q}_2,\dots\}$, the dispersion is quadratic in the momenta in the span of the wave vectors and quartic in those perpendicular to it.

\subsection{Phonon fluctuations and the Landau--Peierls instability}
\label{sec:QLRO}

The anisotropic dispersion has drastic consequences for the order parameter. We briefly review the Landau--Peierls argument and its consequence for the correlation functions~\cite{Peierls:1935, Landau:1937, Caille:1972, ChaikinLubensky:1995}; for pion and chiral condensates it has been given in \cite{Baym:1982ca, Lee:2015bva, Hidaka:2015xza}. Below the gap of $\chi$, only the phonon fluctuates, and to leading order we find
\begin{align}
	\langle \phi(\bm{x})\rangle =&\, \langle \phi_0(\bm{x} + u(\bm{x})\vu*{e}_z)\rangle
	= \int_q \tilde{\phi}_0(q)\, e^{\imag qz} \langle e^{\imag qu}\rangle\nonumber\\[1ex]
	\approx&\, \int_q \tilde{\phi}_0(q)\, e^{\imag qz}\, e^{-\frac{q^2}{2}\langle u^2\rangle}\,,
	\label{eq:PhiExpectation}
\end{align}
with the phonon fluctuations
\begin{align}
	\langle u^2 \rangle =&\, \int \frac{\mathrm{d}^3q}{(2\pi)^3}\frac{1}{E_u(q)}
	\simeq \int_{q<Q}\frac{\mathrm{d}^3q}{(2\pi)^3}\frac{1}{B q_z^2 + K q_\perp^4}\nonumber\\[1ex]
	=&\, \frac{1}{4\pi\sqrt{BK}}\ln(QL)\,,
	\label{eq:U2}
\end{align}
where the system size $L\sim\mathcal V^{1/3}$ provides the infrared cutoff. Hence, the phonon fluctuations diverge logarithmically in infinite volume. Then, every Fourier component of the background with $q\neq0$ is suppressed by $e^{-q^2\langle u^2\rangle/2}\to0$, and only its spatial average survives,
\begin{align}
	\langle \phi(\bm x)\rangle = \tilde{\phi}_0(0)\,.
	\label{eq:PhiAverage}
\end{align}
For the helix, the spatial average vanishes, and so does $\langle\phi\rangle$. Evidently, one-dimensional modulated long-range order is impossible in three dimensions~\cite{Peierls:1935, Landau:1937, LandauLifshitz:SP1}.

The dependence on the dimension follows from power counting. As the phonon is soft in the transverse directions, the modes with a given small energy $E_u$ have $q_z\sim(E_u/B)^{1/2}$ but $q_\perp\sim(E_u/K)^{1/4}$, and hence $q_z\sim q_\perp^2$. Substituting $q_z=q_\perp^2 s$ in the $d$-dimensional version of $\langle u^2\rangle$, we arrive at
\begin{align}
	\langle u^2\rangle\simeq\int\frac{\mathrm dq_z\,\mathrm d^{d-1}q_\perp}{(2\pi)^d}\,\frac{1}{Bq_z^2+Kq_\perp^4}
	\propto\int\mathrm dq_\perp\,q_\perp^{d-4}\,,
	\label{eq:U2d}
\end{align}
which diverges logarithmically in $d=3$, diverges as a power for $d<3$, and is finite for $d>3$. Accordingly, single-$Q$ order has the lower critical dimension $d=3$. This is one dimension higher than for a homogeneous condensate, whose Goldstone modes disperse as $q^2$ and destroy long-range order only for $d\leq2$. Note that patterns modulated in two or three independent directions have fewer soft directions and can order in $d=3$~\cite{ChaikinLubensky:1995}.

However, the modulation is not destroyed completely. For a background concentrated at $\pm Q$, $\tilde{\phi}_0(p)\propto \delta(p\pm Q)$, the correlation function reads
\begin{align}
	\langle \phi(\bm x)\phi(0)\rangle =&\, \big\langle \phi_0(\bm{x} + u(\bm{x})\vu*{e}_z)\, \phi_0( u(0)\vu*{e}_z)\big\rangle\nonumber\\[1ex]
	\approx&\, \Phi^2 \cos(Qz)\, \big\langle e^{\imag Q(u(\bm x)-u(0))}\big\rangle\nonumber\\[1ex]
	=&\, \Phi^2 \cos(Qz)\,e^{-\frac{Q^2}{2}\langle[u(\bm x)-u(0)]^2\rangle}\nonumber\\[1ex]
	\propto&\, \Phi^2 \cos(Qz)\left\{
		\begin{array}{lr}
			|x_\perp|^{-2\eta_C}, & z=0\,,\\[1ex]
			|z|^{-\eta_C}, & x_\perp = 0\,,
		\end{array}\right.
	\label{eq:Correlator}
\end{align}
with the Caill\'e exponent~\cite{Caille:1972}
\begin{align}
	\eta_C = \frac{Q^2}{8\pi\sqrt{BK}}\,.
	\label{eq:Caille}
\end{align}
Hence, correlations decay algebraically instead of exponentially, and the modulated phase in $d=3$ has quasi-long-range order. Phonon interactions add logarithmic corrections~\cite{Grinstein:1981}, which are small on the scales considered here.

In the fRG, the infrared cutoff of the phonon fluctuations is provided by the RG-scale $k$. The regulator suppresses modes with $E_u\lesssim k^2$, that is $q_z\lesssim k$ and $q_\perp\lesssim\sqrt{k}$, and we are led to
\begin{align}
	\langle u^2\rangle \simeq \frac{1}{8\pi\sqrt{BK}} \ln(1/k)\,,
	\label{eq:U2k}
\end{align}
where the factor $1/2$ relative to $\ln L$ originates in $q_\perp\sim\sqrt k$. At finite $k$, the fluctuations are finite and the condensate does not vanish. However, it vanishes algebraically for $k\to 0$,
\begin{align}
	\rho_0(k)\propto e^{-Q^2\langle u^2\rangle} \propto k^{\eta_C}\,.
	\label{eq:Rho0k}
\end{align}
Accordingly, the scale dependence of the condensate distinguishes three cases,
\begin{align}
	\hspace{-0.3cm}\rho_0(k\to0)
	\begin{cases}
		\to\rho_0(0)>0 & \text{long-range order,}\\[1ex]
		\propto k^{\eta_C}\to0 & \text{quasi-long-range order,}\\[1ex]
		=0 \text{ for } k<k_* & \text{disorder,}
	\end{cases}
	\label{eq:Rho0Cases}
\end{align}
where $k_*>0$ is a finite scale. Correspondingly, the logarithmic derivative $\eta_{\rm eff}=\partial_t\ln\rho_0$ tends to zero for long-range order. Here, $t=\ln k$ is the RG-time, up to a constant. In turn, a plateau at a non-vanishing value is the fRG signature of QLRO, as in the low-temperature phase of the two-dimensional $O(2)$ model~\cite{Berezinskii:1970pzv, Berezinskii:1972fet, Grater:1994qx}. In summary, the scale dependence of the condensate in the flow provides us with a direct test of the Landau--Peierls scenario, which is used in \Cref{sec:Results}.

\section{Explicit construction of the phonon}
\label{sec:PhononsExplicit}

In this Section, we construct the phonon explicitly for the $O(2)$ model. The normal modes of a helical condensate have first been computed for charged pion condensates in \cite{Baym:1982ca}. The Nambu--Goldstone modes of the dual chiral density wave, a helix in the $(\sigma,\pi_3)$ plane, and of the real kink crystal have been derived in \cite{Lee:2015bva, Hidaka:2015xza}. Moreover, the two-point function on the helix of the $O(N)$ scalar theory has been analysed perturbatively in \cite{Pisarski:2020dnx}. Here, we repeat the construction in the rotated frame, which is the form used in our fRG truncation. Specifically, we compute the two-point function on the helical background and show that it contains a mode with the phonon dispersion~\labelcref{eq:PhononDispersion}. For the sake of transparency, we use the simplest truncation that supports a helix,
\begin{align}
	\Gamma[\phi] = \int_x\left\{ \frac{1}{2}\phi_a\, {\cal P}(-\partial^2)\phi_a + V(\rho)\right\},
	\label{eq:SimpleTruncation}
\end{align}
with the effective potential $V$ and a momentum-dependent but field-independent kinetic function ${\cal P}(p)$ with ${\cal P}(0)=0$. The field dependence of the kinetic term in our fRG computation is taken into account in \Cref{app:TwoPoint}.

\paragraph{The helix.}

If ${\cal P}(p)$ takes its minimum at $p=Q>0$ and $V'(0)+{\cal P}(Q)<0$, the ground state is a helix, that is a chiral spiral,
\begin{align}
	\phi_0(\bm x) =&\, \sqrt{2\rho_0}\,\big(\cos(Q z), \sin(Q z)\big),\nonumber\\[1ex]
	|\phi_0(\bm x)|^2 =&\, 2\rho_0\,.
	\label{eq:HelixBackground}
\end{align}
This state has a constant $\rho$ and a single momentum, and hence it minimises the potential and the kinetic term simultaneously. Its two parameters, $\rho_0$ and $Q$, are determined by the equations of motion
\begin{align}
	0 =&\, Q\partial_Q {\cal P}(Q)\,,\nonumber\\[1ex]
	0 =&\, \rho_0\partial_{\rho_0}\left[ {\cal P}(Q)\rho_0 + V(\rho_0)\right].
	\label{eq:EoMSimple}
\end{align}
The second equation entails $V'(\rho_0) = -{\cal P}(Q)$, which replaces the homogeneous condition $V'(\rho_0)=0$.

\paragraph{Rotated frame.}

As for the dual chiral density wave in quark matter~\cite{Nakano:2004cd}, the helix can be mapped to a homogeneous background by the local $O(2)$ rotation
\begin{align}
	\tilde\phi(\bm x) =&\, \mathcal R(\bm Q\cdot \bm x)\,\phi(\bm x)\,,\nonumber\\[1ex]
	\mathcal R(\theta) =&\,
	\begin{pmatrix} \cos\theta & \sin\theta\\[1ex] -\sin\theta & \cos\theta
	\end{pmatrix}\,,
	\label{eq:Rotation}
\end{align}
with $\tilde\phi = (\tilde\sigma,\tilde\pi)$. In the rotated frame, the background is given by $\tilde\phi_0 = (\sqrt{2\rho_0},0)$. The field invariant $\rho = \tilde\phi^2/2$ is unchanged, and hence the effective potential stays local in the rotated fields, as the rotation only acts on the momentum-dependent terms. The rotation~\labelcref{eq:Rotation} is diagonal in the complex combinations of the fields,
\begin{align}
	\phi_1\pm\imag\phi_2 = e^{\pm\imag\bm Q\cdot \bm x}\,\big(\tilde\sigma\pm\imag\tilde\pi\big),
	\label{eq:ComplexCombinations}
\end{align}
and the phase only shifts the momentum in the kinetic function, ${\cal P}(-\partial^2)\,e^{\pm\imag\bm Q\cdot \bm x} = e^{\pm\imag\bm Q\cdot \bm x}\,{\cal P}\big(|{-\imag}\partial\pm\bm Q|\big)$. In terms of $\tilde\phi=(\tilde\sigma,\tilde\pi)$, the kinetic term takes the form
\begin{align}
	\Gamma_{\mathrm{kin}} = \frac12\int_p \tilde\phi^{T}(-p)
	\begin{pmatrix} K_s & \imag K_a\\[1ex] -\imag K_a & K_s
	\end{pmatrix}
	\tilde\phi(p)\,,
	\label{eq:GammaKinRotated}
\end{align}
with the symmetric and antisymmetric parts of the shifted kinetic term,
\begin{align}
	K_{s,a}(\bm p) = \frac{{\cal P}(|\bm p+\bm Q|) \pm {\cal P}(|\bm p-\bm Q|)}{2}\,.
	\label{eq:KsKa}
\end{align}
The complex combinations $\tilde\sigma\pm\imag\tilde\pi$ diagonalise this matrix with the eigenvalues ${\cal P}(|\bm p+\bm Q|)$ and ${\cal P}(|\bm p-\bm Q|)$, and they are nothing but the original fields at the shifted momenta $\bm p\pm\bm Q$. The helix breaks translations along $\bm Q$ and $O(2)$ rotations down to their combination. It is invariant under a translation together with a rotation by the opposite angle. In the rotated frame, this residual symmetry is an ordinary translation. Hence, the background is homogeneous and momentum is conserved exactly.

\paragraph{Two-point function.}

\begin{figure}[t]
	\centering
	\includegraphics[width=\columnwidth]{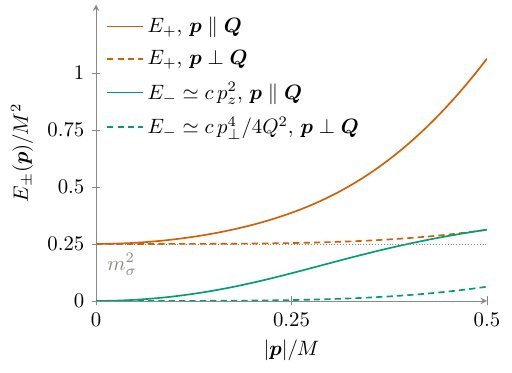}
	\caption{Eigenvalues $E_\pm$ of the two-point function~\labelcref{eq:G2N2} on the helix, for ${\cal P}(p)=-p^2+p^4/M^2$ ($Q^2=M^2/2$) and $m_\sigma^2=0.25M^2$, for momenta along $\bm Q$ (solid) and perpendicular to it (dashed). The upper band is the amplitude mode with gap $m_\sigma^2$ (dotted). The lower band is the gapless phonon: quadratic along $\bm Q$, quartic and much softer perpendicular to it.\hspace*{\fill}}
	\label{fig:BandsN2}
\end{figure}

Adding the potential, we arrive at the two-point function on the helix,
\begin{align}
	\Gamma^{(2)}_{\tilde\phi\tilde\phi}(\bm p) =
	\begin{pmatrix}
		\Delta K_s(\bm p) + m_\sigma^2 & \imag K_a(\bm p)\\[1ex]
		-\imag K_a(\bm p) & \Delta K_s(\bm p)
	\end{pmatrix}\,,
	\label{eq:G2N2}
\end{align}
where we have used the equation of motion, $V'(\rho_0) = -{\cal P}(Q) = -K_s(0)$, with $\Delta K_s(\bm p) = K_s(\bm p) - K_s(0)$ and $m_\sigma^2 = 2\rho_0V''(\rho_0)$. At $\bm p = 0$, the radial mode $\tilde\sigma$ has the mass $m_\sigma^2$, while the $\tilde\pi\tilde\pi$ entry and the off-diagonal mixing vanish. The two eigenvalues are given by
\begin{align}
	E_\pm(\bm p) = \Delta K_s(\bm p) + \frac{m_\sigma^2}{2} \pm \sqrt{\frac{m_\sigma^4}{4} + K_a^2(\bm p)}\,,
	\label{eq:Epm}
\end{align}
and $E_-(\bm p\to0) = 0$ is the gapless band of \labelcref{eq:MasslessState}. Both bands are depicted in \Cref{fig:BandsN2}.
%

\paragraph{The phonon.}

For the helix, the decomposition~\labelcref{eq:UChi} simply amounts to polar coordinates in the rotated frame. For the displaced helix we have
\begin{align}
	\mathcal R(\bm Q\cdot \bm x)\,\phi_0\big(\bm x+u(\bm x)\vu*{e}_z\big)\nonumber\\[1ex]
	&\hspace{-2cm}= \sqrt{2\rho_0}\,\big(\cos(Qu),\sin(Qu)\big),
	\label{eq:DisplacedHelix}
\end{align}
and the phonon is the phase of $\tilde\sigma+\imag\tilde\pi$, $u = \arg(\tilde\sigma+\imag\tilde\pi)/Q$, while $\chi$ is its modulus, the radial mode $\tilde\sigma$. To linear order, this leads us to
\begin{align}
	\tilde\pi = \sqrt{2\rho_0}\,Q\,u\,,
	\label{eq:PiU}
\end{align}
and the constraint~\labelcref{eq:Constraint} is satisfied trivially, as $\partial_z\phi_0$ points along $\tilde\pi$. Hence, the rotated-frame pion is the phonon. Note that the internal $O(2)$ rotation does not give rise to an independent Goldstone mode, as it acts as a translation on the helix, $\mathcal R(-\alpha)\,\phi_0(\bm x) = \phi_0(\bm x+\alpha\vu*{e}_z/Q)$.

\paragraph{Dispersion.}

We decompose $\bm p = (p_\perp, p_z)$ relative to $\bm Q = Q\vu*{e}_z$. With ${\cal P}'(Q) = 0$ and $|\bm p\pm\bm Q| - Q \simeq \pm p_z + p_\perp^2/(2Q)$, we find
\begin{align}
	{\cal P}(|\bm p\pm\bm Q|) - {\cal P}(Q) \simeq c\Big(\pm p_z + \frac{p_\perp^2}{2Q}\Big)^2\,,
	\label{eq:KinExpanded}
\end{align}
with $c = {\cal P}''(Q)/2$.
This leads us to
\begin{align}
	K_s - {\cal P}(Q) \simeq c\,\Big[p_z^2 + \frac{p_\perp^4}{4Q^2}\Big],\qquad K_a\simeq \frac{c\,p_zp_\perp^2}{Q}\,.
	\label{eq:KsKaExpanded}
\end{align}
Hence, the gapless eigenvalue is given by
\begin{align}
	E_-(\bm p) = c\Big[p_z^2 + \frac{p_\perp^4}{4Q^2}\Big] + \mathcal O\Big(\frac{c^2p_z^2p_\perp^4}{Q^2m_\sigma^2},\,p_z^2p_\perp^2,\,p_z^4\Big).
	\label{eq:EpiN2}
\end{align}
This is the smectic form~\labelcref{eq:PhononDispersion}. The $p_\perp^4$ term has a simple geometric interpretation: the minimum of ${\cal P}$ is the sphere $|\bm p| = Q$, and a transverse momentum moves along this sphere, leaving the minimum only at second order in $p_\perp^2/Q$. The mixing $K_a^2/m_\sigma^2$ with $\tilde\sigma$ only enters at higher order, as the mixed derivative of the effective action on the helix with respect to $\rho_0$ and $Q$ is ${\cal P}'(Q) = 0$ in this truncation. For a field-dependent ${\cal P}(\rho,p)$, the mixing reduces $B$, see~\labelcref{eq:BKTrunc}.

Importantly, only the point $\bm p=0$ of the rotated frame is gapless, which is the momentum $\bm Q$ in the original frame. On the rest of the moat sphere, $|\bm p+\bm Q|=Q$ with $\bm p\neq0$, one shifted kinetic term is at its minimum while the other is not, $\Delta_-\equiv{\cal P}(|\bm p-\bm Q|)-{\cal P}(Q)>0$, and we have
\begin{align}
	E_-=\frac{\Delta_-+m_\sigma^2}{2}-\sqrt{\frac{m_\sigma^4}{4}+\frac{\Delta_-^2}{4}}>0\,,
	\label{eq:EMinusMoat}
\end{align}
for $m_\sigma^2>0$. Only for $m_\sigma^2\to0$ does $E_-$ vanish on the whole sphere. Hence, a finite amplitude stiffness confines the soft modes to the vicinity of the single point $\bm p=0$, where they form the phonon~\labelcref{eq:EpiN2}, and the phonon fluctuations diverge only logarithmically in $d=3$. We emphasise that this is specific to $N=2$. For $N>2$, the components perpendicular to the plane of the helix do not mix with $\tilde\sigma$, and their inverse static propagator has a double zero on the whole sphere $|\bm p|=Q$. In perturbation theory, these modes generate the linear infrared divergences found in \cite{Pisarski:2020dnx}.
In the normalisation of $u$, we have $\Gamma_u^{\mathrm{eff}} = 2\rho_0Q^2E_-$, and the elastic constants read
\begin{align}
	B = \rho_0\,Q^2\,{\cal P}''(Q)\,,\qquad K = \frac{\rho_0}{4}\,{\cal P}''(Q)\,.
	\label{eq:BKSimple}
\end{align}
The coefficient $B$ in \labelcref{eq:BKSimple} agrees with the general result~\labelcref{eq:Ward}, which provides a non-trivial check. On the helix, the effective action per volume reads
\begin{align}
	\frac{\Gamma[\phi_0]}{\mathcal{V}} = \rho_0\,{\cal P}(Q) + V(\rho_0)\,,
	\label{eq:GammaHelix}
\end{align}
and hence $Q^2\partial_Q^2\Gamma[\phi_0]/\mathcal{V} = \rho_0Q^2{\cal P}''(Q)$. The minimisation over $\rho_0$ does not contribute, since $\partial_{\rho_0}\partial_Q$ of \labelcref{eq:GammaHelix} is ${\cal P}'(Q)=0$, and likewise $B_\perp = Q\rho_0{\cal P}'(Q) = 0$. In summary, the Caill\'e exponent~\labelcref{eq:Caille} of the helix reads
\begin{align}
	\eta_C = \frac{Q}{4\pi\rho_0\,{\cal P}''(Q)}\,.
	\label{eq:EtaSimple}
\end{align}
This concludes the explicit construction of the phonon of the helix and of its elastic constants.

\section{The Brazovskii mechanism}
\label{sec:Brazovskii}

Before we turn to the results, we discuss the transition between the helical (QLRO) state and a disordered state whose dispersion still has a moat. It has been shown in \cite{Brazovskii:1975} that fluctuations turn this transition into a first-order one, and the mechanism has later been worked out for block copolymers and convective patterns in \cite{Fredrickson:1987, Hohenberg:1995}. The argument has two parts. First, the gap of the disordered state with a moat cannot vanish. Second, a non-vanishing gap next to an existing helical minimum enforces a double well. The first part is Brazovskii's original argument, which we briefly review. The second part rephrases the resulting first-order transition in terms of the helix effective potential of our truncation.

In the disordered state, the softest modes lie on the sphere $|\bm{q}|=Q$. Close to it, the inverse propagator is given by $\Delta+\kappa(|\bm{q}|-Q)^2$, with the gap $\Delta$ and the curvature $\kappa$ of the moat. For a thin shell, $\Delta\ll \kappa Q^2$, the loop over it is effectively one-dimensional,
\begin{align}
	\int\frac{\mathrm d^3q}{(2\pi)^3}\, \frac{1}{\Delta + \kappa(|\bm{q}|-Q)^2}\simeq\frac{Q^2}{2\pi\sqrt{\kappa\Delta}}\,,
	\label{eq:ShellLoop}
\end{align}
and diverges for $\Delta\to0$. In $d$ dimensions the shell contributes a term proportional to $Q^{d-1}/\sqrt{\kappa\Delta}$. Hence, the divergence persists in every dimension as long as $Q>0$, and so does the argument. This loop is the fluctuation correction to the gap itself. With a repulsive coupling $\lambda>0$, the gap satisfies the self-consistent (Hartree) relation~\cite{Brazovskii:1975, Hohenberg:1995}
\begin{align}
	\Delta=\Delta_{\rm bare}+\lambda\,\frac{Q^2}{\pi\sqrt{\kappa\Delta}}\,,
	\label{eq:Hartree}
\end{align}
and the correction grows without bound for $\Delta\to0^+$. Hence, $\Delta>0$ for every $\Delta_{\rm bare}$, however negative. The disordered state stays locally stable and its gap never closes. In contrast, for a minimum at $Q=0$ we have
\begin{align}
	\int\frac{\mathrm d^3q}{(2\pi)^3}\, \frac{1}{\Delta + Z\bm{q}^2}=\text{const}-\frac{\sqrt\Delta}{4\pi Z^{3/2}}\,,
	\label{eq:LoopHomogeneous}
\end{align}
and the correction stays finite. Then, $\Delta$ can reach zero, and a continuous transition is possible.

\begin{figure*}[t]
	\centering
	\begin{subfigure}[t]{0.48\textwidth}
		\centering
		\includegraphics[width=\textwidth]{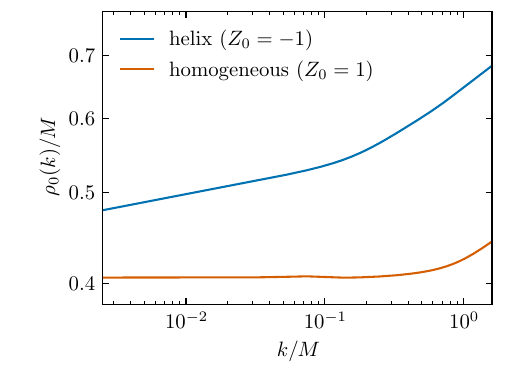}
		\caption{Condensate.}
		\label{fig:QLROCondensate}
	\end{subfigure}
	\hfill
	\begin{subfigure}[t]{0.48\textwidth}
		\centering
		\includegraphics[width=\textwidth]{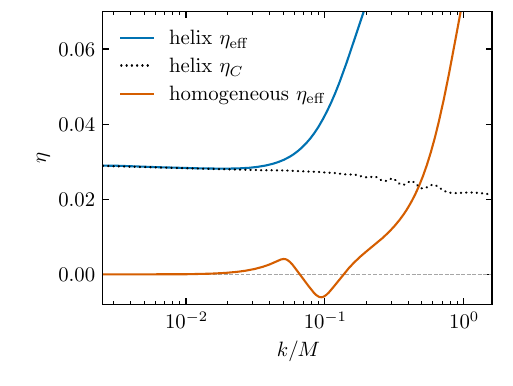}
		\caption{Local exponent.}
		\label{fig:QLROExponent}
	\end{subfigure}
	\caption{Helix at $(Z_0, m_0^2) = (-1,-0.5M^2)$ in $d=3$. (a) Condensate $\rho_0(k)$, compared with a homogeneous condensate at $(Z_0,m_0^2)=(1,-0.5M^2)$. (b) Local exponent $\eta_{\rm eff}=\partial_t\ln\rho_0$ and Caill\'e exponent $\eta_C$, \labelcref{eq:EtaCk}, evaluated with the flowing elastic constants. Below $k\approx0.03M$ the helix follows $\rho_0\propto k^{\eta_C}$, the signature of quasi-long-range order, while the homogeneous condensate saturates.\hspace*{\fill}}
	\label{fig:QLRO}
\end{figure*}

It remains to show that a non-vanishing gap enforces a double well. To this end, we consider the effective action per volume on a helix with general amplitude and wave number, $W(\rho,Q)=\Gamma[\phi=\sqrt{\rho}e^{\imag Qz}]/\mathcal{V}$, with the complex field $\phi=(\phi_1+\imag\phi_2)/\sqrt2$. Its form in our truncation is given in~\labelcref{eq:EffectiveSpiralPotential}. We define its envelope as the minimum over $Q$ at fixed $\rho$. In a truncation with an effective potential and a field-dependent kinetic term, it reads
\begin{align}
	\Omega(\rho)=\min_Q W(\rho,Q)=V(\rho)+\underset{\leq 0}{\underbrace{\rho\,\min_Q{\cal P}(\rho,Q)}}\,,
	\label{eq:Envelope}
\end{align}
where the second term is non-positive as ${\cal P}(\rho,0)=0$. By the envelope theorem, the slope of $\Omega$ at the origin is the gap of the disordered state on its moat,
\begin{align}
	\Delta_0=\Omega'(0)=V'(0)+{\cal P}_{\min}(0)\,.
	\label{eq:GapMoat}
\end{align}
In the helical phase, $\Omega$ has a minimum at $\rho_0>0$, and hence $\Omega'<0$ just below $\rho_0$. A continuous transition would require $\rho_0\to0$ together with $\Delta_0\to0$ from below, with a single well throughout. As $\Delta_0$ cannot reach zero, the helical minimum has to coexist with $\Delta_0>0$. Then, $\Omega'$ is positive at the origin and negative below $\rho_0$. If it changes sign only once in between, it crosses zero at some $0<\rho_b<\rho_0$, and $\Omega$ has a barrier at $\rho_b$ and a second local minimum at $\rho=0$. The global minimum jumps between the two, and the transition is of first order.

In the fRG, the same mechanism is at work scale by scale. Mean-field theory in the UV has $\Delta_0<0$. When $k$ is lowered, the fluctuations lift $\Omega'$ most where the fluctuation masses are smallest, that is at $\rho=0$, due to the factor $1/\sqrt{\Delta}$ in~\labelcref{eq:ShellLoop}. If the masses grow with $\rho$, the lift decreases with $\rho$. Then, $\Omega'(0)$ turns positive while $\Omega'$ below $\rho_0$ is still negative, and the barrier forms. Accordingly, a truncation has to carry a $\rho$ dependence of the fluctuation masses at finite momentum. In our truncation, it is provided by the part $b_k$ of the kinetic function that is linear in $\rho$, and by a momentum-dependent coupling $h_k$ between the fluctuations of $\rho$, see \Cref{app:FieldDependence}. For $k\to0$ the effective action becomes convex~\cite{Berges:2000ew, Litim:2006nn}, and the double well turns into a flat (Maxwell) part of $\Omega$, while the discontinuity in $\rho_0$ remains. The regulator cuts the loop off at $\Delta\sim k^2$, and hence the argument applies for $k^2\ll \kappa Q^2$. This concludes our discussion of the Brazovskii mechanism.

\section{Results}
\label{sec:Results}

In this Section, we present our results. We solve the flow of the effective action in a truncation with the effective potential $V_k(\rho)$, the momentum-dependent coupling $h_k(p^2)$ between the fluctuations of $\rho$, and the momentum- and field-dependent kinetic function
\begin{align}
	{\cal P}_k(\rho,p^2) = a_k(p^2) + \rho\, b_k(p^2)\,,
	\label{eq:KinResults}
\end{align}
see \Cref{app:TruncationAnsatz}. The flow starts at $k_{\rm UV}=10M$ with the classical action, and uses a regulator that is adapted to the moat. The truncation, the regulator and the flow equations are discussed in \Cref{app:Truncation,app:FlowEquations}, and their numerical solution in \Cref{app:Numerics}. In this truncation, the elastic constants of the phonon follow from $a_k$, $b_k$ and $V_k$ at every scale, see~\labelcref{eq:BKTrunc}. Hence, the Caill\'e exponent~\labelcref{eq:Caille} becomes a function of $k$, see~\labelcref{eq:EtaCk}, and can be compared to the scale dependence of $\rho_0$.

We start our investigation with a single helical trajectory in $d=3$, and compare the decay of its condensate with the Caill\'e exponent in \Cref{sec:ResultsQLRO}. In \Cref{sec:Dimension}, this is repeated for $3<d\leq5$. Then, we map out the phase structure in the plane of the UV parameters in \Cref{sec:PhaseDiagram}, and determine the order of the transitions from cuts across the phase boundaries in \Cref{sec:TransitionOrder}. Finally, we discuss the point where the three phases meet in \Cref{sec:EndPoint}.

\subsection{Quasi-long-range order of the helix in \texorpdfstring{$d=3$}{d=3}}
\label{sec:ResultsQLRO}

\begin{figure*}[t]
	\centering
	\begin{subfigure}[t]{0.48\textwidth}
		\centering
		\includegraphics[width=\textwidth]{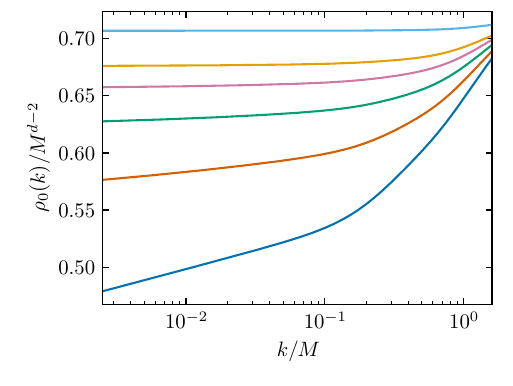}
		\caption{Condensate.}
		\label{fig:DimensionCondensate}
	\end{subfigure}
	\hfill
	\begin{subfigure}[t]{0.48\textwidth}
		\centering
		\includegraphics[width=\textwidth]{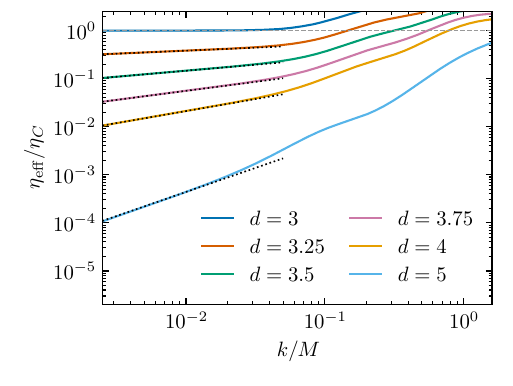}
		\caption{Ratio of the exponents.}
		\label{fig:DimensionRatio}
	\end{subfigure}
	\caption{Helix at $(Z_0, m_0^2) = (-1,-0.5M^2)$ in $d=3,\dots,5$. (a) Condensate $\rho_0(k)$, with the colour coding of the dimensions given in (b). (b) Ratio of the local exponent $\eta_{\rm eff}=\partial_t\ln\rho_0$ to $\eta_C$, evaluated with the $d=3$ expression~\labelcref{eq:EtaCk} in every dimension. Only in $d=3$ does $\eta_{\rm eff}$ lock to $\eta_C$. For $d>3$ the ratio decays as $k^{(d-3)/2}$ (dotted), and $\rho_0$ saturates.\hspace*{\fill}}
	\label{fig:Dimension}
\end{figure*}

We first consider a single helical trajectory in $d=3$ with the UV parameters
\begin{align}
	(Z_0, m_0^2) = (-1, -0.5M^2)\,.
	\label{eq:RefPoint}
\end{align}
At mean-field level, the condensate and the wave number of the helix are given by
\begin{align}
	\rho_0 = 0.75M\,,\qquad Q = 0.707M\,.
	\label{eq:RefPointMF}
\end{align}
In the flow, the wave number of the helix, $Q_0$, stays almost constant, with $Q_0=0.697M$ in the IR, while $\rho_0$ decreases, see \Cref{fig:QLRO}. Above $k\approx0.1M$, this is the generic reduction of the condensate by fluctuations. Below $k\approx0.03M$, the decrease turns into a power law, $\rho_0\propto k^{\eta}$, and the local exponent $\eta_{\rm eff} = \partial_t\ln\rho_0$ develops a plateau. The plateau persists down to $k=2.5\times10^{-3}M$, the lowest scale we resolve, see \Cref{app:Numerics}.

Importantly, the value of the plateau is the one predicted by the phonon. Over more than a decade in $k$, $\eta_{\rm eff}$ agrees within a few percent with the Caill\'e exponent~\labelcref{eq:EtaCk}, evaluated at each $k$ with the flowing $Q_k=Q_0(k)$, $B_k$ and $K_k$ of~\labelcref{eq:BKTrunc}, see \Cref{fig:QLROExponent}. For comparison, the homogeneous trajectory at $(Z_0,m_0^2)=(1,-0.5M^2)$ in the same truncation saturates with $\rho_0\to0.403M$ and $\eta_{\rm eff}\to0$, as it must for the long-range order of a homogeneous $O(2)$ condensate in $d=3$. The agreement with $\eta_C$ also holds at other points of the helical phase, with $\eta_C$ between $0.013$ and $0.039$, and it is stable under variations of the numerical scheme. These checks are collected in \Cref{app:Systematics}.

This is strong evidence for the Landau--Peierls scenario of \Cref{sec:QLRO}. The helix survives the fluctuations with a finite amplitude at every finite $k$, and its decrease follows a power law with the exponent fixed by the elastic constants of the phonon. We emphasise that two ingredients of the truncation are pivotal for resolving this delicate feature. First, the momentum dependence of the kinetic term has to be resolved on the scale $|p-Q_0|\sim k$. Second, the projection has to be on-shell, so that the phonon is exactly gapless, see \Cref{app:Projection}. An off-shell projection gaps the phonon at a scale of order $k$, and turns the power law into an apparent but unphysical saturation, see \Cref{app:Systematics}.

\subsection{Non-integer dimension}
\label{sec:Dimension}

As discussed in \Cref{sec:QLRO}, the Landau--Peierls instability is specific to $d\leq3$. With the anisotropic scaling $q_z\sim q_\perp^2$, the phonon fluctuation~\labelcref{eq:U2d} is infrared finite for $d>3$, and its regulated version approaches the limit as $k^{(d-3)/2}$. Then, the helix has true long-range order, and $\eta_{\rm eff}\to0$ for $k\to0$. As the fRG can be formulated in arbitrary $d$, we can follow this crossover continuously. The trajectory of \Cref{sec:ResultsQLRO} is shown in \Cref{fig:Dimension} for $d=3,3.25,3.5,3.75,4$ and $5$. In $d=3$, $\eta_{\rm eff} / \eta_C = 1$ within $0.5\%$ from $k=0.01M$ down to $2.5\times10^{-3}M$. In turn, for $d>3$ the local exponent $\eta_{\rm eff}$ has no plateau and decays as a power of $k$, $\eta_{\rm eff}\propto k^{(d-3)/2}$, as predicted by the phonon argument, see the dotted lines in \Cref{fig:DimensionRatio}. Accordingly, $\rho_0$ approaches a finite limit.

In summary, the flows corroborate the phonon picture: the helix shows quasi-long-range order at the lower critical dimension $d=3$ of single-$Q$ order, and long-range order above it, with the approach to saturation dictated by the phonon.

\subsection{Phase diagram}
\label{sec:PhaseDiagram}

\begin{figure*}[t]
	\centering
	\includegraphics[width=\textwidth]{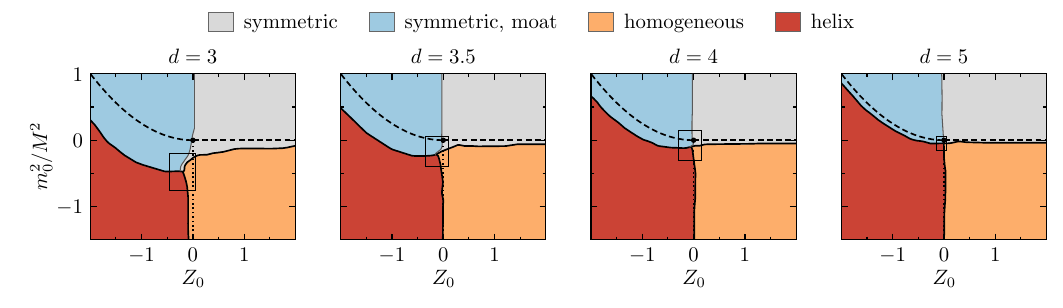}
	\caption{Phase structure as a function of the UV parameters $(Z_0,m_0^2)$ in $d=3$, $3.5$, $4$ and $5$, for $\lambda=M^{4-d}$, classified at $k=10^{-2}M$. Solid black: phase boundaries; grey: moat line inside the symmetric phase. Dashed: mean-field phase boundaries; dotted: mean-field helix--homogeneous boundary; dot: mean-field Lifshitz point. Boxes: the regions shown in \Cref{fig:PhaseZoom}.\hspace*{\fill}}
	\label{fig:PhaseMaps}
\end{figure*}
\begin{figure*}[t]
	\centering
	\includegraphics[width=\textwidth]{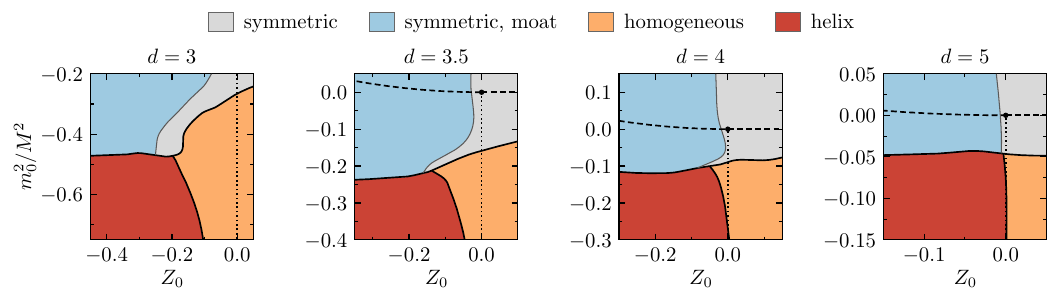}
	\caption{Region of \Cref{fig:PhaseMaps} where the phases meet. For $d\leq4$ the moat line (grey) ends on the boundary of the helix before the meeting point, and a strip of the symmetric phase without a moat borders the helix. In $d=5$ the four regions meet in one point.\hspace*{\fill}}
	\label{fig:PhaseZoom}
\end{figure*}
\begin{figure*}[t]
	\centering
	\begin{subfigure}[t]{0.48\textwidth}
		\centering
		\includegraphics[width=\textwidth]{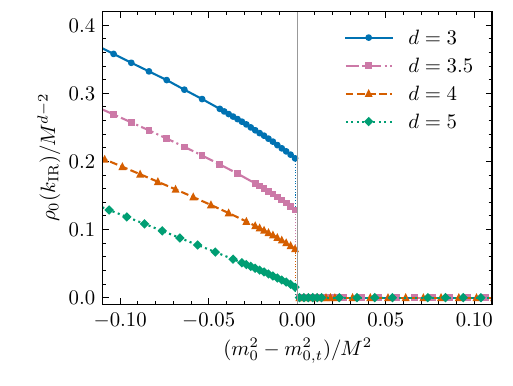}
		\caption{Helix--moat.}
		\label{fig:CutsHelixMoat}
	\end{subfigure}
	\hfill
	\begin{subfigure}[t]{0.48\textwidth}
		\centering
		\includegraphics[width=\textwidth]{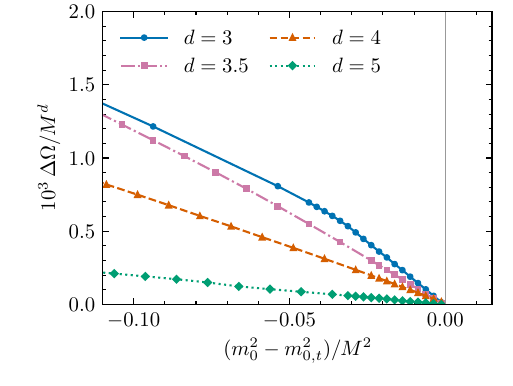}
		\caption{Metastable minimum.}
		\label{fig:CutsMetastable}
	\end{subfigure}
	\\[2ex]
	\begin{subfigure}[t]{0.48\textwidth}
		\centering
		\includegraphics[width=\textwidth]{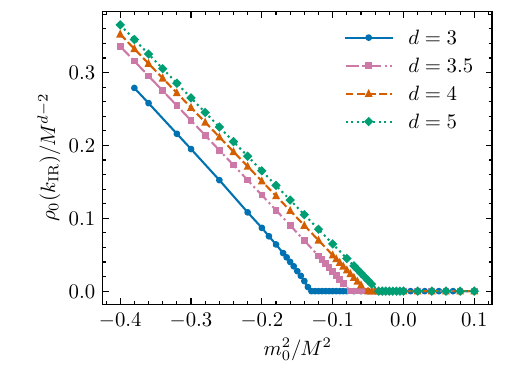}
		\caption{Symmetric--homogeneous.}
		\label{fig:CutsHomSym}
	\end{subfigure}
	\hfill
	\begin{subfigure}[t]{0.48\textwidth}
		\centering
		\includegraphics[width=\textwidth]{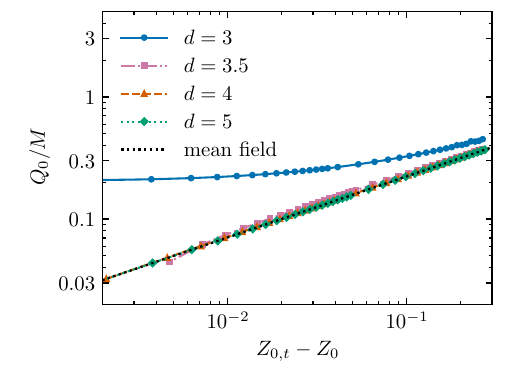}
		\caption{Helix--homogeneous.}
		\label{fig:CutsHelixHom}
	\end{subfigure}
	\caption{Cuts across the phase boundaries in $d=3$, $3.5$, $4$ and $5$. (a) Helix--moat transition at $Z_0=-0.5$: $\rho_0$ against the distance to the transition at $m_{0,t}^2=-0.466$, $-0.236$, $-0.111$ and $-0.004M^2$; dotted lines mark the jump. (b) Free energy $\Delta\Omega$ of the metastable minimum at $\rho=0$ along the same cuts. (c) Symmetric--homogeneous transition at $Z_0=1$. (d) Helix--homogeneous transition at $m_0^2=-0.5M^2$: $Q_0$ against the distance to the transition; black dotted: mean field. Only flows that reach $k_{\rm IR}=3\times10^{-3}M$ are shown, and the points in (d) are those on which the flow follows the helix down to $k_{\rm IR}$.\hspace*{\fill}}
	\label{fig:Cuts}
\end{figure*}

The phase structure in the plane of the UV parameters $(Z_0,m_0^2)$ at fixed $\lambda=M^{4-d}$ is shown in \Cref{fig:PhaseMaps} for $d=3$, $3.5$, $4$ and $5$, and the region where the phases meet is shown in \Cref{fig:PhaseZoom}. Each flow is classified by its ground state at $k=10^{-2}M$ as symmetric, homogeneous or helical. The symmetric phase is further classified by whether its dispersion has a moat, see \Cref{app:Numerics}. The order of the transitions and the resulting nature of the meeting point in each dimension are summarised in \Cref{tab:Order}, and are discussed in \Cref{sec:TransitionOrder,sec:EndPoint}, see also \Cref{fig:Cuts}.

\begin{table}[t]
	\centering
	\setlength{\tabcolsep}{6.5pt}%
	\begin{tabular}{l|c|c|c|c}
		\hline\hline
		\rule[-1.9ex]{0pt}{5.4ex}transition & $d=3$ & $d=3.5$ & $d=4$ & $d=5$\\
		\hline
		\rule{0pt}{3.5ex}sym.--hom. & 2nd & 2nd & 2nd & 2nd\\[1ex]
		helix--moat & 1st & 1st & weak 1st & weak 1st\\[1ex]
		\rule[-1.9ex]{0pt}{0pt}helix--hom. & 1st & unres. & unres. & 2nd\\
		\hline
		\rule[-1.9ex]{0pt}{5.4ex}meeting point & CEP & (no LP) & (no LP) & LP\\
		\hline\hline
	\end{tabular}
	\caption{Order of the phase transitions found in $d=3$, $3.5$, $4$ and $5$ (sym.: symmetric, hom.: homogeneous; 1st, 2nd: first and second order; unres.: unresolved; CEP: critical end point, LP: Lifshitz point). The nature of the meeting point is inferred from the order of the lines away from it and from the end of the moat line (\Cref{sec:PhaseDiagram,sec:EndPoint}). In $d=3.5$ and $d=4$ no jump of $Q_0$ is resolved, but the moat line ends before the meeting point, which speaks against a Lifshitz point (brackets).\hspace*{\fill}}
	\label{tab:Order}
\end{table}

In all four dimensions, the phase diagram has the topology of the mean-field one in \Cref{fig:MeanField}, with a helix for $Z_0<0$, homogeneous order for $Z_0>0$, and the symmetric phase above. Deep in the ordered region, the boundary between helix and homogeneous order lies close to $Z_0=0$. Towards the meeting point it bends to negative $Z_0$, and the more so the lower the dimension. This reflects the weak renormalisation of the kinetic term: fluctuations mainly act on the mass and shift the ordering lines to lower $m_0^2$. For the same reason, the boundary between the disordered phase with and without a moat stays at its mean-field position $Z_0=0$ away from the ordering lines. Close to them, it bends to negative $Z_0$, as the fluctuations reduce $|Z|$ there, where $Z=\partial_{p^2}a_k(p)|_{p=0}$ is the running coefficient of $p^2$. Hence, for $d\leq 4$ a strip of the disordered phase next to the ordered phases has no moat.

Where this strip meets the ordered phases decides the nature of the meeting point. At a continuous transition into the homogeneous phase, the soft mode of the disordered phase sits at $p=0$, and hence the disordered phase has no moat there. With a moat, the gap would close first at $|p|=Q$, and the disordered phase would order into a helix. Accordingly, the moat can only border the helix, as in mean-field theory, and the moat line can only reach the meeting point if $Z$ vanishes there together with the gap. This is the defining property of a Lifshitz point. If, in turn, the symmetric--homogeneous line ends as an ordinary critical line, as at a critical end point, the disordered phase close to the meeting point has $Z>0$ at small momenta. Then, by continuity, a part of the disordered phase without a moat also borders the helix, and the moat line ends on the helix line at a finite distance from the meeting point.

Such a strip is seen in \Cref{fig:PhaseZoom} in $d=3$, $3.5$ and $4$, where the disordered phase borders the helix without a moat between the end of the moat line and the meeting point. The strip is resolved in all three dimensions, and is narrowest in $d=4$. Below $k=10^{-2}M$ the symmetric phase does not change any more, and the end of the moat line does not move. However, ordered flows close to the meeting point still melt, and helices that melt late join the symmetric phase without a moat. Hence, the strip only grows if the flow is continued to $k_{\rm IR}$. Its length is not converged in $k$, but its existence is not affected. In $d=5$, the moat line ends at the meeting point within our resolution, and the helix, the homogeneous phase and the disordered phase with and without a moat meet in one point.

\subsection{Order of the transitions}
\label{sec:TransitionOrder}

We determine the order of the transitions from cuts across the phase boundaries, see \Cref{fig:Cuts}, with the resolution given in \Cref{app:Numerics}.
Along each cut we follow $\rho_0$ and $Q_0$ together with all local minima of $\Omega_k$, and the result is summarised in \Cref{tab:Order}. The nature of the meeting point is discussed in \Cref{sec:EndPoint}.

\begin{figure*}[t]
	\centering
	\begin{subfigure}[t]{0.48\textwidth}
		\centering
		\includegraphics[width=\textwidth]{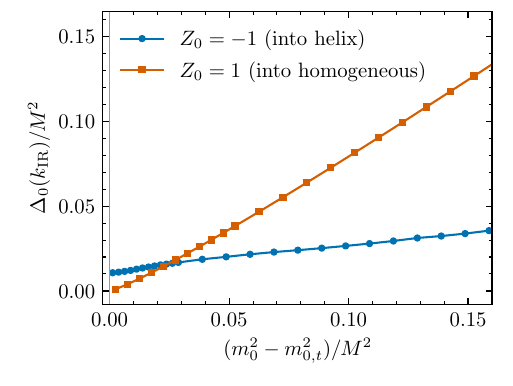}
		\caption{Gap of the disordered phase in $d=3$.}
		\label{fig:GapGap}
	\end{subfigure}
	\hfill
	\begin{subfigure}[t]{0.48\textwidth}
		\centering
		\includegraphics[width=\textwidth]{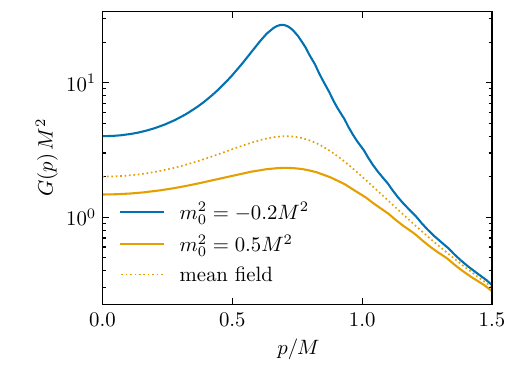}
		\caption{Static correlation function in $d=3$.}
		\label{fig:GapCorrelation}
	\end{subfigure}
	\caption{Gap and static correlation function of the disordered phase: (a) Gap of the disordered phase on its moat, $\Delta_0=V'(0)+\min_pa(p)$, in $d=3$, as a function of the distance $m_0^2-m_{0,t}^2$ to the transition at $m_{0,t}^2$, approached from the disordered side: into the helix at $Z_0=-1$ and into the homogeneous phase at $Z_0=1$. Towards the helix the gap stays finite, as at a first-order transition; towards the homogeneous phase it closes, within our resolution linearly, as at a continuous transition. (b) Static correlation function in $d=3$ at $Z_0=-1$, close to the helical transition ($m_0^2=-0.2M^2$) and far from it ($m_0^2=0.5M^2$); dotted: mean field at $m_0^2=0.5M^2$.\hspace*{\fill}}
	\label{fig:Gap}
\end{figure*}
%

\paragraph{Helix--moat.}

The transition from the disordered moat phase into the helix is of first order in all dimensions, see \Cref{fig:CutsHelixMoat,fig:CutsMetastable}. On the helical side, the flow develops a second, metastable minimum of $\Omega_k$ at $\rho=0$. Its free energy above the helix decreases towards the transition, where the two minima exchange stability and $\rho_0$ jumps to zero. This is the double well of the Brazovskii mechanism discussed in \Cref{sec:Brazovskii}. At $Z_0=-0.5$, the jump is $0.20M$ in $d=3$ and decreases with the dimension, down to $0.015M^3$ in $d=5$. The most direct signature of the first-order transition is the gap $\Delta_0$ of the disordered phase on its moat, that is the slope~\labelcref{eq:GapMoat} of $\Omega_k$ at the origin, see \Cref{fig:GapGap}. Towards the continuous homogeneous transition, $\Delta_0$ vanishes, within our resolution linearly in $m_0^2$. Towards the helix, in contrast, it stays finite, with $\Delta_0\approx10^{-2}M^2$ at $Z_0=-1$ in $d=3$: the gap of the disordered moat phase does not close, as in Brazovskii's argument. In $d=4$, the gap at the transition is smaller but still finite, $\Delta_0\approx5\times10^{-3}M^2$ at $Z_0=-1$. Close to the transition, the static correlation function $G(p)=1/\Gamma^{(2)}(p)$ is strongly peaked at the moat momentum, see \Cref{fig:GapCorrelation}. The peak value $G(p_{\min})$ exceeds $G(0)$ by a factor of seven at $m_0^2=-0.2M^2$, a distance $0.17M^2$ from the helical transition. This enhancement at non-vanishing momentum without a divergence is precisely the property of the moat regime that particle correlations in heavy-ion collisions are sensitive to~\cite{Pisarski:2021qof, Rennecke:2023xhc, Nussinov:2024erh}.

\paragraph{Symmetric--homogeneous.}

At $Z_0=1$, the condensate decreases continuously to zero and no metastable minimum appears, see \Cref{fig:CutsHomSym}. Hence, the transition is continuous in all dimensions, as expected.

\paragraph{Helix--homogeneous.}

At mean-field level, this transition is continuous for $N=2$. With ${\cal P}\simeq Zp^2+Yp^4$ at small momenta, the wave number of the helix vanishes as $Q_0^2=-Z/(2Y)$~\cite{Hornreich:1975zz}. Below $d=4$, fluctuations rule this out. For $Q\to0$, the elastic constants~\labelcref{eq:BKTrunc} reduce to
\begin{align}
	B\simeq 8Y\rho_0Q^4\,,\qquad K\simeq 2Y\rho_0Q^2\,.
	\label{eq:BKSmallQ}
\end{align}
Then, the phonon fluctuations of the helix grow with decreasing wave number,
\begin{align}
	Q^2\langle u^2\rangle\propto\frac{Q^{d-4}}{Y\rho_0}\,,\qquad \eta_C\overset{d=3}{=}\frac{1}{32\pi Y\rho_0\,Q}\,.
	\label{eq:SmallQ}
\end{align}
Accordingly, for $d<4$ a helix with a small wave number is destroyed by its own phonon fluctuations, and $Q_0$ cannot vanish continuously. Then, the transition into the homogeneous phase is of first order, or the two ordered phases are separated by a disordered region. In turn, for $d>4$ the phonon fluctuations vanish with $Q$, and the continuous mean-field transition survives, while $d=4$ is marginal. This is the same power counting that leads to $d_l=4$ for the Lifshitz point~\cite{Hornreich:1975zz, Grest:1978}. First-order transitions between a uniform and a modulated ordered phase are known from mean-field theory with spin-space anisotropy~\cite{Michelson:1977c} and from models with a scalar order parameter such as the ANNNI model~\cite{Selke:1988}. They have also been found in renormalisation-group studies of anisotropic XY models with competing interactions~\cite{Grinstein:1982}. Our data follow this pattern, see \Cref{fig:CutsHelixHom}. In $d=3$, $Q_0$ jumps to zero at the transition. On the cut at $m_0^2=-0.5M^2$ the last helical point has $Q_0=0.21M$, and the first homogeneous point lies $0.015$ further in $Z_0$, where a continuous transition would give at most $Q_0\approx0.09M$. Deeper in the ordered phase, where $\rho_0$ is larger, the jump is smaller, $0.15M$ at $m_0^2=-0.75M^2$, as expected from~\labelcref{eq:SmallQ}. In $d=4$ and $d=5$ we resolve no jump, and $Q_0$ vanishes as $(Z_{0,t}-Z_0)^{1/2}$ with the mean-field amplitude, where $Z_{0,t}$ is the value of $Z_0$ at the transition. In $d=4$, the flows on the homogeneous side of the cut stop before $k_{\rm IR}$, and only the helical side is resolved. In $d=3.5$, we resolve no jump either: $Q_0^2$ stays linear in $Z_0$, and $Q_0$ decreases continuously.

\subsection{The critical end point and the Lifshitz point}
\label{sec:EndPoint}

Close to the meeting point of the three phases, the helical, homogeneous and disordered minima of $\Omega_k$ are nearly degenerate, and the flow cannot be followed reliably down to $k_{\rm IR}$. Moreover, the field dependence of the kinetic term drives the first-order transitions, but it enters our truncation only to linear order in $\rho$. Hence, we do not expect it to be quantitative where three minima compete. Accordingly, we infer the nature of the meeting point from the order of the transition lines away from it, see \Cref{tab:Order}, and from the end point of the moat line, see \Cref{sec:PhaseDiagram}, and do not quote its location.

In $d=3$, the three lines keep their order as far as we can follow them towards the meeting point. The symmetric--homogeneous line is continuous, and the helix--moat line is of first order. The helix--homogeneous line is of first order as well, with a jump of $Q_0$ that is larger where $\rho_0$ is smaller, see \Cref{sec:TransitionOrder}, as expected from the phonon fluctuations~\labelcref{eq:SmallQ}. A Lifshitz point would require $Q_0$ to vanish continuously along the helix--homogeneous line towards the meeting point, which is excluded by~\labelcref{eq:SmallQ} for $d<4$. Hence, the line of continuous symmetric--homogeneous transitions terminates on the first-order line that encloses the helix, and the meeting point is a critical end point~\cite{Barbosa:1992}. The moat line corroborates this independently, as it ends on the helix line well before the meeting point, see \Cref{fig:PhaseZoom}.

In $d=4$ and $d=5$, we resolve no jump on the helix--homogeneous line, and $Q_0\propto(Z_{0,t}-Z_0)^{1/2}$ with the mean-field amplitude, see \Cref{fig:CutsHelixHom}. In $d=5$, the moat line also reaches the meeting point, and all four regions meet in one point, as at a Lifshitz point. Whether the first-order helix--moat line also turns continuous there is beyond the resolution of our truncation. In the marginal dimension $d=4$, in contrast, the moat line ends before the meeting point, as in $d=3$. This indicates that $Z$ does not vanish at the meeting point, and that the latter is not a Lifshitz point. This is consistent with $d=4$ being the lower critical dimension, where the Goldstone fluctuations at the Lifshitz point only diverge logarithmically. Moreover, the phonon fluctuations~\labelcref{eq:SmallQ} of the helix no longer grow for $Q\to0$, and a jump of $Q_0$, if present, is too small to be resolved on our cuts. For the isotropic Lifshitz point of the $O(2)$ theory in $d=4$, indications of a line of fixed points have been reported in fRG studies~\cite{Zappala:2018khg, Zappala:2019rhp, Defenu:2020fpt}. This is similar to the Berezinskii--Kosterlitz--Thouless phase in two dimensions. In the $Z_2$ theory, $N=1$, the isotropic Lifshitz fixed point still exists in $d=4$~\cite{Kockler:2026jaz}. This suggests that the absence of a Lifshitz point indicated by our data in $d=4$ is due to the Goldstone modes of the $O(2)$ theory.

For $3<d<4$, \labelcref{eq:SmallQ} predicts a first-order helix--homogeneous line, and hence a critical end point. However, the jump of $Q_0$ shrinks rapidly with $d$, and is below $0.05M$ already in $d=3.5$, see \Cref{fig:CutsHelixHom}. Hence, we cannot establish the critical end point from this line alone, but it is supported by the moat-free strip along the helix, which we also resolve in $d=3.5$, see \Cref{fig:PhaseZoom}. With increasing dimension, the meeting point moves towards the mean-field Lifshitz point at the origin. In summary, our results show that the Lifshitz point of mean-field theory is replaced by a critical end point in $d=3$, and they indicate the absence of a Lifshitz point up to the marginal dimension $d=4$.

\section{Conclusions}
\label{sec:Conclusions}

In the present work, we have studied the $O(2)$ model with a higher-derivative kinetic term, the simplest field theory with a moat regime and a helical phase, with the fRG in arbitrary dimension. Our truncation resolves the momentum and field dependence of the kinetic term around the moat, and the on-shell projection on the helical background keeps the phonon exactly gapless. In $d=3$, the helix survives the fluctuations, and its condensate decreases as $\rho_0\propto k^{\eta}$ over more than a decade in $k$. The exponent $\eta$ agrees with the Caill\'e exponent within a few percent at four points of the helical phase and under a change of the regulator shape, see \Cref{fig:QLRO} and \Cref{tab:QLRO2,tab:Scheme}. This is strong evidence for the quasi-long-range order of the helix, and hence for the Landau--Peierls instability being captured by the fRG. We hasten to add that this is not a proof, as it is obtained within a truncation. In turn, for $d>3$ the condensate approaches a finite value with $\eta_{\rm eff}\propto k^{(d-3)/2}$, as dictated by the phonon phase space, see \Cref{fig:Dimension}.

The phase diagrams in $d=3$, $3.5$, $4$ and $5$ have the topology of the mean-field one, with the ordering lines shifted to lower $m_0^2$, see \Cref{fig:PhaseMaps}. Away from the meeting point of the three phases, the disordered phase keeps its moat up to the helix, and this transition is of first order. Accordingly, the flow develops a metastable disordered minimum, and the gap of the disordered phase stays finite at the transition, see \Cref{fig:Cuts,fig:Gap}. Close to the ordered phases, the moat closes already at negative $Z_0$. In $d=3$, the helix--homogeneous transition is of first order as well, as expected below the lower critical dimension $d_l=4$ of the Lifshitz point, where the phonon fluctuations of a helix with a small wave number grow as $Q^{d-4}$. The jump of $Q_0$ shrinks with increasing $d$, and for $d\geq3.5$ we resolve none.

The immediate vicinity of the meeting point is beyond the resolution of our truncation: the three minima of $\Omega_k$ are nearly degenerate there, and the field dependence of the kinetic term is only taken into account to linear order in $\rho$. Instead, the nature of the meeting point is decided by the end of the moat line. The moat cannot border the homogeneous phase across a continuous transition, and it can only reach the meeting point at a Lifshitz point, where $Z$ vanishes together with the gap. For $d\leq4$, the moat closes before the meeting point, and a part of the disordered phase without a moat borders the helix, see \Cref{fig:PhaseZoom}. Together with the first-order helix--homogeneous transition in $d=3$, this entails that the Lifshitz point of mean-field theory is replaced by a critical end point, at which the continuous line terminates on the first-order line enclosing the helix. In the marginal dimension $d=4$, the same strip indicates that the meeting point is not a Lifshitz point, although the jump of $Q_0$ is below our resolution. Only in $d=5$ do the helix, the homogeneous phase and the disordered phase with and without a moat meet in one point, as at a Lifshitz point.

For QCD, our results support the picture of a moat regime as a robust property of the disordered phase, rather than a precursor that necessarily ends in modulated order. However, the moat closes before the critical end point in $d=3$. Similarly, the critical end point of QCD and its low-energy effective theories is found at the edge of the moat regime or close to it~\cite{IPS2026, Kockler:MoatyEndPoint}. Where a chiral spiral forms at finite temperature, its static fluctuations are three-dimensional~\cite{Baym:1982ca, Lee:2015bva, Hidaka:2015xza}. Hence, for $N=2$ its order is quasi-long-ranged, with an algebraic decay of correlations governed by the elastic constants. Lattice simulations of the static model find an exponentially damped, oscillating correlator for $N=2$~\cite{Winstel:2024qle}. Their parameter point, $(Z_0,m_0^2)=(-1,0)$ up to the normalisation of the quartic coupling, lies in the disordered moat phase of our phase diagram, where such a correlator is expected. A lattice test of quasi-long-range order requires points inside the helical phase and volumes that contain many periods of the helix. Whether the additional transverse modes for $N>2$ disorder the spiral completely, as argued in \cite{Pisarski:2020dnx}, remains to be studied. In any case, the relevant observable for signatures of inhomogeneous phases is not a condensate but the moat-shaped, power-law enhanced correlation function.

The present work can be extended in several directions. A first natural extension is a kinetic term with a more complete field dependence, which would also resolve the fine structure of the coexistence region close to the critical end point. Further extensions are multi-$Q$ patterns and topological defects, whose unbinding melts the quasi-long-range-ordered helix. Finally, the $O(4)$ model coupled to quarks connects directly to the chiral phase structure of QCD at large density. We hope to report on respective results in the near future.

\begin{acknowledgments}
	V.S. is indebted to ITP Heidelberg for hospitality and for creating a stimulating environment that led to this work, and thanks the ExtreMe Matter Institute EMMI for support through a visiting professorship. V.S. thanks T. Sch\"afer and N. Mullins for discussions on inhomogeneous phases of $N=1$ lattice theories. K.K. acknowledges funding by the GSI Helmholtzzentrum für Schwerionenforschung and by HGS-HIRe for FAIR. We thank R. Pisarski, F. Rennecke, F. Sattler, Y. Seif, A. Tsvelik and S. Yin for discussions. This research is supported by the ExtreMe Matter Institute EMMI at the GSI Helmholtzzentrum für Schwerionenforschung, Darmstadt, Germany. This work is funded by the Deutsche Forschungsgemeinschaft (DFG, German Research Foundation) under Germany's Excellence Strategy EXC 2181/1 - 390900948 (the Heidelberg STRUCTURES Excellence Cluster) and the Collaborative Research Centre SFB 1225 - 273811115 (ISOQUANT). The code used in this work is based on the DiFfRG framework~\cite{Sattler:2024ozv}. Claude (Anthropic; Opus 5.5, Opus 5.6 and Fable 5.2) was used under the direction of the authors to implement the flow equations and debug the implementation. It was also used for plotting scripts, to analyse the numerical data, and to draft and revise parts of the text. The authors checked all derivations, code and results, and take full responsibility for the content. Among other things, the results were compared to an independently written solver (using Julia). The derivation, numerical code and data that support this work are available from the authors upon reasonable request.
\end{acknowledgments}

\appendix

\section{Truncation and regulator}
\label{app:Truncation}

In this Appendix, we discuss the truncation and the regulator. The truncation is introduced in \Cref{app:TruncationAnsatz}, including the two-point functions on the helix in \Cref{app:TwoPoint}, and the r\^ole of the field dependence of the kinetic term is discussed in \Cref{app:FieldDependence}. The regulator is constructed in \Cref{app:Regulator}, and the projection of the flow on the truncation is summarised in \Cref{app:Projection}. The flow equations are given in \Cref{app:FlowEquations}, and their numerical solution is described in \Cref{app:Numerics}.

\subsection{Truncation}
\label{app:TruncationAnsatz}

We write the two-component field in terms of the complex field $\phi = (\phi_1 + \imag \phi_2)/\sqrt{2}$ with $\rho=|\phi|^2$, and use the truncation
\begin{align}
	\Gamma_k[\phi] =&\, \int_x \bigg\{ \phi^* {\cal P}_k\left(\rho,-\partial^2\right) \phi + V_k(\rho)\nonumber\\[1ex]
	&\hspace{1cm}+ \frac{1}{2}(\rho-\rho_0)\,h_k\left(-\partial^2\right)(\rho-\rho_0)\bigg\},
	\label{eq:Truncation}
\end{align}
with
\begin{align}
	{\cal P}_k(\rho,0)=0\,,\qquad h_k(0) = 0\,,
	\label{eq:Normalisation}
\end{align}
and hence $V_k$ is uniquely defined as the $p=0$ part of $\Gamma_k$. With $h_k(0)=0$, the coupling $h_k$ only couples to the fluctuations of $\rho$ about $\rho_0$. It is the momentum-dependent generalisation of the $(\partial\rho)^2$ term in the first order of the derivative expansion, see the review \cite{Dupuis:2020fhh} and references therein. Its r\^ole is discussed in \Cref{app:FieldDependence}.

In general, the kinetic function ${\cal P}_k(\rho,-\partial^2)$ is fully field-dependent. Approximation schemes that resolve the full momentum dependence of the two-point function together with its field dependence have been put forward in \cite{Blaizot:2005xy}. Here, we restrict ourselves to a first-order Taylor expansion in $\rho$,
\begin{align}
	{\cal P}_k(\rho,p^2) = a_k(p^2) + \rho\, b_k(p^2)\,,
	\label{eq:KinTrunc}
\end{align}
where the field-dependent part is understood with the Hermitian ordering $\tfrac12\rho\,[\phi^*b_k(-\partial^2)\phi+\text{c.c.}]$, which renders the action real. On a helical background $\phi_0=\sqrt{\rho_0}e^{\imag Qz}$, the effective action per volume reads
\begin{align}
	W_k(\rho_0, Q) =&\, \frac{\Gamma_k[\sqrt{\rho_0}e^{\imag Qz}]}{\mathcal{V}} \nonumber\\[1ex]
	=&\, V_k(\rho_0) + \rho_0a_k(Q^2) + \rho_0^2 b_k(Q^2)\,.
	\label{eq:EffectiveSpiralPotential}
\end{align}
This is an effective potential for helical states, and it reduces to $V_k$ at $Q=0$. Its global minimum in $(\rho_0,Q)$ determines the phase: disordered for $\rho_0=0$, homogeneously ordered for $\rho_0>0$ and $Q=0$, and helical for $\rho_0>0$ and $Q>0$.

\subsubsection{Two-point functions on the helix}
\label{app:TwoPoint}

On constant backgrounds, ordered or disordered, the two-point function has the standard form. On the helix, in contrast, it mixes the momenta $\bm p\pm\bm Q$. In the rotated frame~\labelcref{eq:Rotation}, the fluctuations are given by $\delta\phi = e^{\imag Qz}(\sigma+\imag\pi)/\sqrt{2}$, and we define the shifted parts of the kinetic functions,
\begin{align}
	a^\pm(p) =&\, \frac{1}{2}\left[a(|\bm{p}+\bm{Q}|)\pm a(|\bm{p}-\bm{Q}|)\right],\nonumber\\[1ex]
	b^\pm(p) =&\, \frac{1}{2}\left[b(|\bm{p}+\bm{Q}|)\pm b(|\bm{p}-\bm{Q}|)\right],
	\label{eq:ShiftedKin}
\end{align}
with $a^+(0)=a(Q)$ and $b^+(0)=b(Q)$. The stationarity conditions of~\labelcref{eq:EffectiveSpiralPotential} read
\begin{align}
	0 =&\, \rho_0\partial_{\rho_0} W = \rho_0 \left( V'(\rho_0) + a(Q) + 2\rho_0 b(Q) \right),\nonumber\\[1ex]
	0 =&\, Q\partial_Q W = \rho_0Q\,\partial_Q\left[a(Q)+\rho_0 b(Q)\right],
	\label{eq:EoMHelix}
\end{align}
that is, $Q$ minimises ${\cal P}(\rho_0,Q)$, and we denote the solution by $(\rho_0,Q_0)$. With~\labelcref{eq:EoMHelix}, the two-point function on the helix reads
\begin{align}
	\Gamma^{(2)}_{\pi\pi}(p) =&\, a^+(p) - a^+(0) + \rho_0\left[b^+(p)-b^+(0)\right],\nonumber\\[1ex]
	\Gamma^{(2)}_{\sigma\sigma}(p) =&\, 2\rho_0\left[V''(\rho_0) + 2b^+(0)\right] + a^+(p) - a^+(0) \nonumber\\[1ex]
	&\hspace{1cm}+ 3\rho_0\left[b^+(p)-b^+(0)\right] + 2\rho_0\, h(p)\,,\nonumber\\[1ex]
	\Gamma^{(2)}_{\sigma\pi}(p) =&\, \imag\left[a^-(p) + 2\rho_0 b^-(p)\right].
	\label{eq:G2HelixTrunc}
\end{align}
At $p=0$, it is diagonal and $\Gamma^{(2)}_{\pi\pi}(0)=0$, and hence the pion is massless. Its Schur complement gives the phonon, $\Gamma_u^{\rm eff} = B p_z^2 + K p_\perp^4 + \dots$ in the normalisation $\pi=\sqrt{2\rho_0}\,Q\,u$, with
\begin{align}
	B =&\, Q^2\left[W_{QQ} - \frac{W_{\rho Q}^2}{W_{\rho\rho}}\right]\nonumber\\[1ex]
	=&\, \rho_0 Q^2\left[{\cal P}''(Q) - \frac{\rho_0\, b'(Q)^2}{V''(\rho_0) + 2 b(Q)}\right],\nonumber\\[1ex]
	K =&\, \frac{\rho_0}{4}\,{\cal P}''(Q)\,,\qquad {\cal P}(Q) = a(Q) + \rho_0 b(Q)\,,
	\label{eq:BKTrunc}
\end{align}
where the primes denote derivatives with respect to $Q$ at fixed $\rho_0$. The first form of $B$ is the Ward identity~\labelcref{eq:Ward}, as the second derivative of $\min_\rho W(\rho,Q)$ with respect to $Q$ is given by $W_{QQ}-W_{\rho Q}^2/W_{\rho\rho}$. The second term is the mixing of the phonon with the amplitude mode. It only arises for a field-dependent kinetic term, and it reduces $B$. Note that there is no $p_\perp^2$ term, in agreement with~\labelcref{eq:WardPerp}. With~\labelcref{eq:BKTrunc}, the Caill\'e exponent~\labelcref{eq:Caille} becomes a prediction of the truncation at every $k$,
\begin{align}
	\eta_C(k) = \frac{Q_k^2}{8\pi\sqrt{B_kK_k}}\,,
	\label{eq:EtaCk}
\end{align}
which we compare to the scale dependence of $\rho_0$ in \Cref{sec:Results}.

\subsection{Field dependence of the kinetic term}
\label{app:FieldDependence}

A field-independent kinetic term ${\cal P}_k(p)$ is not sufficient for three reasons. First, all vertices then derive from $V(\rho)$ and carry no momentum dependence. In the symmetric phase, the two-point function is then only renormalised by a momentum-independent tadpole, and the kinetic term does not flow at all: the moat of the disordered phase stays frozen at its UV form. Second, the Brazovskii mechanism of \Cref{sec:Brazovskii} requires the gap at the moat, $\Gamma^{(2)}(|\bm p|=Q)$, to depend on $\rho$. Only then is the fluctuation correction to $\Omega'$ largest at $\rho=0$ and smaller towards $\rho_0$, which is what builds up the barrier. Third, the minimum of a field-independent kinetic term sits at the same momentum for every $\rho$, and the wave number of the condensate cannot depend on its amplitude. However, at a first-order transition between the helix and the homogeneous phase, the two competing minima of $\Omega_k$ differ both in $Q_0$ and in $\rho_0$. This requires ${\cal P}_k(\rho,p)$ to have its minimum at $Q>0$ for one value of $\rho$ and at $p=0$ for the other.

In our truncation, this field dependence is carried by two functions. On a constant background, the kinetic function of the Goldstone mode is $a+\rho b$, and that of the radial mode is $a+3\rho b+2\rho h$. Hence, $b_k(p^2)$ renders both field-dependent, and $h_k(p^2)$ allows the radial mode to differ from the value $a+3\rho b$ that $b$ alone would fix. Both functions enter the three- and four-point vertices with their full momentum dependence, and through these vertices $a_k$, $b_k$ and $h_k$ also flow in the symmetric phase.

\subsection{Regulator}
\label{app:Regulator}

We use a regulator that is adapted to the moat and tailor-made for numerical stability,
\begin{align}
	R_k(p) =&\, D_k\, r\left(\frac{\varepsilon(p)}{D_k}\right),\nonumber\\[1ex]
	\varepsilon(p) =&\, {\cal P}(\rho_R,p) - \min_q{\cal P}(\rho_R,q)\,,\nonumber\\[1ex]
	D_k =&\, k^2+ \frac{k^4}{M^2}\,,
	\label{eq:Regulator}
\end{align}
with the polynomial-exponential shape function
\begin{align}
	r(x) = \exp\left(-\sum_{n=1}^8 \frac{x^n}{n}\right),
	\label{eq:ShapeFunction}
\end{align}
see \cite{Ihssen:2024miv, IPS2026}. For $x<1$, we have $r(x)\simeq1-x$, and hence $\varepsilon+R_k\simeq D_k$: within the shell $\varepsilon\lesssim D_k$ the regulated kinetic term is constant, as for the flat regulator~\cite{Litim:2000ci, Litim:2001up}, while $r$ is smooth and decays rapidly for $x>1$. Moreover, $x+r(x)\geq1$ for all $x$, and the regulated kinetic term is bounded from below by $\min{\cal P}+D_k$. For a kinetic term with a general, non-polynomial momentum dependence, this requires a regulator that depends on the full kinetic function. Furthermore, this shape function strengthens the numerical convexity restoration, as it raises the order of the pole in the Wetterich equation.
Further details can be found in \cite{Zorbach:2024zjx, Ihssen:2024miv, IPS2026}.

Finally, the regulator is centred on the minimum of the kinetic term. Hence, it acts on the softest modes by construction, which for a moat lie on the shell $|\bm p|\simeq p_{\min}$. In the rotated frame of the helix, this is the region around vanishing momentum.

As the regulator term is quadratic in the field, $R_k$ cannot depend on $\rho$, and the field-dependent kinetic term has to be evaluated at an expansion point $\rho_R$. The natural choice is the minimum $\rho_0$. However, close to first-order transitions $\rho_0$ jumps as a function of $k$. Then, the regulator would be discontinuous in $k$, and $\partial_tR_k$ would contain terms proportional to $\delta(k-k_{\rm jump})$. We therefore let the expansion point relax smoothly towards $\rho_0$,
\begin{align}
	\partial_t \rho_R = \frac{\rho_R-\rho_0}{\tau}\,,
	\label{eq:RhoR}
\end{align}
with $\tau=0.05$. This choice balances the smoothness of the flow against the speed with which $\rho_R$ follows the minimum: if $\rho_0$ changes slowly, $\rho_R$ stays close to it, while at jumps the two deviate temporarily. Moreover, $\rho_R$ smooths numerical noise in the determination of $\rho_0$. The DiFfRG implementation follows the branches of $\Omega_k$ separately and evaluates the regulator at the current $\rho_0$ of the followed branch instead, see \Cref{app:Numerics}.

Using the full kinetic term in the regulator turns the flow of the kinetic term into an implicit equation, as $\partial_tR_k$ contains $\partial_t{\cal P}_k$. This implicit equation is readily solved, since it is linear in $\partial_t a$ and $\partial_t b$.

\subsection{Flow equations and projection}
\label{app:Projection}

All flows follow from the Wetterich equation~\cite{Wetterich:1992yh},
\begin{align}
	\partial_t\Gamma_k = \frac12\text{Tr}\,G_k\,\partial_t R_k\,,
	\label{eq:Wetterich}
\end{align}
see also \cite{Ellwanger:1993mw, Morris:1993qb}. The parameter $t=\ln(k/k_{\rm UV})$ is the RG-time, and the flow is proportional to the full field-dependent propagator
\begin{align}
	G_k[\phi] = \frac{1}{\Gamma_k^{(2)}[\phi]+R_k}\,,
	\label{eq:Propagator}
\end{align}
where $\Gamma_k^{(2)}$ is the second field derivative of $\Gamma_k$. The dimension only enters through the loop measure, which allows us to work in arbitrary, non-integer $d$. The flow equations are given in \Cref{app:FlowEquations}, and here we summarise how the functions of the truncation are obtained. The potential $V_k$ flows with the loop on a constant background. The functions $a_k$ and $b_k$ are projected from the flow of the helix effective potential $W_k(\rho,Q)$, by matching its value and $\rho$-slope at the minimum $\rho_0$ for every $Q$ on the momentum grid. Finally, $h_k$ follows from the difference of the radial and Goldstone two-point functions on a constant background.

Importantly, the projection of $a_k$ and $b_k$ has to be exactly on-shell. At the stationary point $(\rho_0,Q_0)$, the lower eigenmode of the two-point function on the helix is the gapless phonon of \Cref{sec:PhononsExplicit}, and it is through this mode that the Landau--Peierls logarithm enters the flow of the kinetic term and of $\rho_0$. Any evaluation away from $(\rho_0,Q_0)$ gaps the phonon by $W_{\rho\rho}\,\delta\rho$ and cuts off the logarithm at $k^2\sim W_{\rho\rho}\,\delta\rho$. This holds for a finite-difference stencil in $\rho$ as well as for a lag of the projection point.

\section{Flow equations}
\label{app:FlowEquations}

In this Appendix, we collect the flow equations of our truncation. In $d$ dimensions, the loop measure reads
\begin{align}
	\int\!\frac{\mathrm d^dq}{(2\pi)^d} = \frac{S_{d-1}}{(2\pi)^d}\int_0^\infty\!\mathrm dq\, q^{d-1}\int_{-1}^{1}\!\mathrm dx\,(1-x^2)^{\frac{d-3}{2}}\,,
	\label{eq:LoopMeasure}
\end{align}
with
\begin{align}
	S_{d-1} = \frac{2\pi^{(d-1)/2}}{\Gamma\big(\frac{d-1}{2}\big)}\,,
	\label{eq:SolidAngle}
\end{align}
where $x$ is the cosine of the angle to $\bm Q$ (or to the external momentum).

\paragraph{Potential.}

The potential $V_k(\rho)=W_k(\rho,0)$ flows with the loop on a constant background,
\begin{align}
	\partial_t V = \frac12\int_q \partial_t R_k\left[\frac{1}{H_\sigma+R_k} + \frac{1}{H_\pi+R_k}\right],
	\label{eq:FlowV}
\end{align}
where all functions are evaluated at $q$, and
\begin{align}
	H_\pi =&\, a+V'+\rho\, b\,,\nonumber\\[1ex]
	H_\sigma =&\, a+V'+2\rho V''+3\rho\, b+2\rho\, h\,.
	\label{eq:HPiSigma}
\end{align}
%

\paragraph{Helix effective potential.}

The helix effective potential $W_k(\rho,Q)$ flows with the loop of the two-point function on the helix. For the projection we need it at general $(\rho,Q)$, where the equation of motion~\labelcref{eq:EoMHelix} does not hold. In the basis $\tilde\sigma\pm\imag\tilde\pi$ the regulator is diagonal, $R_\pm = R_k(|\bm q\pm\bm Q|)$, and the two-point function has the diagonal entries $A_\pm$ and the off-diagonal entry $\gamma$,
\begin{align}
	A_\pm =&\, a_\pm + V' + \rho V'' + 2\rho\, (b_\pm + b_Q) + \rho\, h(q)\,,\nonumber\\[1ex]
	\gamma =&\, \rho V'' + \frac{\rho}{2}\left(b_+ + b_-\right) + \rho\, b_Q + \rho\, h(q)\,,
	\label{eq:ApmGamma}
\end{align}
with $a_\pm = a(|\bm q\pm\bm Q|)$, $b_\pm = b(|\bm q\pm\bm Q|)$ and $b_Q = b(Q)$. At the stationary point they reduce to~\labelcref{eq:G2HelixTrunc}. Using $\bm q\to-\bm q$, we arrive at
\begin{align}
	\partial_t W_k(\rho,Q) = \int_q \frac{(A_-+R_-)\,\partial_t R_+}{(A_++R_+)(A_-+R_-)-\gamma^2}\,.
	\label{eq:FlowW}
\end{align}
Since $\partial_t R_+$ is supported on the shell $|\bm q+\bm Q|\simeq p_{\min}$, we integrate in $\bm u = \bm q+\bm Q$.

\paragraph{Projection of $a$ and $b$.}

The truncation gives
\begin{align}
	\mathcal K(\rho,Q)\equiv\frac{W(\rho,Q)-W(\rho,0)}{\rho} = a(Q)+\rho\, b(Q)\,.
	\label{eq:CalK}
\end{align}
We match value and $\rho$-slope of the flow of $\mathcal K$ at the minimum $\rho_0$,
\begin{align}
	\partial_t a(Q) + \rho_0\,\partial_t b(Q) =&\, \partial_t \mathcal K(\rho_0,Q)\,,\nonumber\\[1ex]
	\partial_t b(Q) =&\, \partial_\rho\partial_t \mathcal K(\rho_0,Q)\,,
	\label{eq:ProjAB}
\end{align}
for all $Q$ on the momentum grid. To keep the projection on-shell (\Cref{app:Projection}), we evaluate~\labelcref{eq:ProjAB} at $\rho_0$ itself and impose the equation of motion~\labelcref{eq:EoMHelix}, $V'(\rho_0)=-a(Q_0)-2\rho_0b(Q_0)$, in the integrand. The $\rho$-derivative is computed by forward-mode automatic differentiation through the loop integrand, with the autodiff library~\cite{Leal:2018autodiff} in DiFfRG and with ForwardDiff~\cite{Revels:2016} in the Julia solver. In the symmetric phase the projection point is a small $\rho>0$ (one and a half $\rho$-grid spacings).

\paragraph{Projection of $h$.}

The function $h$ is obtained from the difference of the radial and Goldstone two-point functions on a constant background,
\begin{align}
	\Delta_{\sigma\pi} = \Gamma^{(2)}_{\sigma\sigma}-\Gamma^{(2)}_{\pi\pi} = 2\rho\,\big[V''+b(p)+h(p)\big].
	\label{eq:DeltaSigmaPi}
\end{align}
This leads us to
\begin{align}
	\partial_t h(p) = \frac{\partial_t\Delta_{\sigma\pi}(p)-\partial_t\Delta_{\sigma\pi}(0)}{2\rho_h} - \partial_t b(p)\,.
	\label{eq:FlowH}
\end{align}
The flow $\partial_t\Delta_{\sigma\pi}$ contains the momentum-dependent three- and four-point vertices of the quartic part of $\Gamma_k$. For a quartic term
\begin{align}
	&\int\phi_c\phi_c\phi_a\phi_a\, F(k_1,\dots,k_4)\,,\nonumber\\[1ex]
	&F(k_1,\dots,k_4) = \frac14\, b(k_4^2)+\frac18\, h\big((k_3+k_4)^2\big),
	\label{eq:QuarticTerm}
\end{align}
the four-point vertex is a sum over the three pairings $P$ of the legs,
\begin{align}
	\sum_P\delta_P\,\bigg[\frac12\sum_i b(k_i^2) + \frac12\big(h_{P_1}+h_{P_2}\big)\bigg],
	\label{eq:FourPointVertex}
\end{align}
where $h_{P_j}$ is $h$ at the total momentum of the pair $P_j$. We evaluate $h$ at $\rho_h=\rho_0+\delta\rho$, one $\rho$-grid spacing outside the minimum. This is necessary, as the flattening front of the potential (convexity restoration) sits within one grid cell inside $\rho_0$, and renders $V'''(\rho_0)$ ill-defined on the grid.

\paragraph{Implicit regulator.}

The regulator depends on the kinetic function through $\varepsilon={\cal P}(\rho_R,p)-\min{\cal P}$, and hence $\partial_tR_k$ contains $\partial_t a$ and $\partial_t b$ (\Cref{app:Regulator}). Since~\labelcref{eq:FlowW} is linear in $\partial_t R$, the projection~\labelcref{eq:ProjAB} is a linear system for $(\partial_t a,\partial_t b)$, which we solve directly.

\section{Numerical solution}
\label{app:Numerics}

In this Appendix, we describe the numerical solution of the flow equations of \Cref{app:FlowEquations}. The results shown in the main text are obtained with an implementation in DiFfRG~\cite{Sattler:2024ozv}. As a check, the flow equations are also solved with an independent code written in Julia~\cite{Bezanson:2017}, which is described at the end of this Appendix.

We work in units of $M=1$, with $\lambda=M^{4-d}$, start at $k_{\rm UV}=10M$ with $a=Z_0p^2+p^4/M^2$, $b=h=0$ and $V=m_0^2\,\rho+\lambda\,\rho^2/2$, and integrate down to $k_{\rm IR}$. Unless stated otherwise, $k_{\rm IR}=3\times10^{-3}M$, and the trajectories of \Cref{sec:ResultsQLRO,sec:Dimension} are continued to $10^{-3}M$.

In the ordered phases the potential flattens inside its minimum, as required by convexity, and the flow of $u=V'$ becomes very stiff~\cite{Ihssen:2023qaq}, whereas $a$, $b$ and $h$ change slowly but are expensive to evaluate. Both codes therefore advance $a$, $b$ and $h$ in steps, within which $u$ is integrated with an implicit method. In the flattened region the lowest eigenvalues of the regulated two-point function approach zero. Both codes bound the eigenvalues $\mu$ of $\Gamma_k^{(2)}+R_k$ smoothly from below,
\begin{align}
	\mu\to\epsilon_{\rm fl}D_k\,\left[1+\ln\left(1+e^{(\mu-\epsilon_{\rm fl}D_k)/(\epsilon_{\rm fl}D_k)}\right)\right].
	\label{eq:EigenvalueFloor}
\end{align}
This leaves all eigenvalues $\gtrsim D_k$ unchanged, in particular those of the Goldstone and phonon modes at the minimum. We use $\epsilon_{\rm fl}=10^{-2}$. The flow equations of \Cref{app:FlowEquations} were derived with computer algebra and cross-checked against each other, for example through $\partial_t\Gamma^{(2)}_{\pi\pi}(0)=\partial_\rho\partial_tV$ on a constant background.

In the DiFfRG implementation, $u$ is discretised with finite differences on a uniform $\rho$ grid of 319 points, in conservative upwind form in the flattened region. The kinetic functions $a$, $b$ and $h$ are tables on 64 momentum nodes, and on 128 for the trajectories of \Cref{fig:QLRO,fig:Dimension}. Half of these nodes are clustered around the wave number of the helix, which is taken from earlier flows for the trajectories and the cuts, and from mean-field theory, $p_{\min}=M\sqrt{-Z_0/2}$, for the maps. For $Z_0\geq-0.05$ the nodes are not clustered. The condensate $\rho_0$ of the helix is evolved as a separate variable by the helix loop, rather than taken as the root of $u$, and the regulator is evaluated at the current $\rho_0$, $\rho_R=\rho_0$, instead of following it with~\labelcref{eq:RhoR}. The tables are advanced explicitly with adaptive steps, and $u$ implicitly, in lockstep windows of $\Delta t=0.02$. The helical trajectories of \Cref{fig:QLRO,fig:Dimension} are shown for $k\geq2.5\times10^{-3}M$: below this scale $\eta_C$ in $d=3$ and $3.25$ depends on the width of the clustered momentum region.

Besides the helix, the code follows two further branches. It switches to the homogeneous branch when $Q_0$ reaches zero, when the depth $|{\cal P}(\rho_0,Q_0)|/D_k$ of the moat falls below a quarter of its maximum along the flow, or when a homogeneous minimum of $\Omega_k$ becomes lower than the helical one. On this branch, $\rho_0$ is the root of $u$, and $a$, $b$ are projected from the two-point function on the constant background. This projection is exact there, since the constant background has no phonon. The code switches to the disordered branch when $\rho=0$ becomes the lowest minimum of $\Omega_k$, when $\rho_0$ reaches the lowest grid points or its extrapolation vanishes within the next window, or when the helical branch can no longer be followed while $\rho=0$ is a local minimum, $\Omega_k'(0)=V'(0)+\min_pa(p)\geq0$. A first-order transition shows up as an exchange of the lowest minimum, or a switch of branch, within the flow.

In every window all local minima of $\Omega_k$ on the grid are recorded, and the class of a flow is that of the lowest minimum. Flows on the maps are classified at $k=10^{-2}M$: symmetric for $\rho_0=0$, homogeneous for $Q_0<0.02M$ and helical otherwise. The symmetric phase has a moat if the minimum of its dispersion lies at $p_{\min}>0.02M$. For thresholds between $0.01M$ and $0.04M$ the end of the moat line does not change for $d\leq4$ and moves by $0.005$ in $Z_0$ in $d=5$, which is within the uncertainty of the meeting point. Each map consists of 675 to 830 flows on lattices refined across the phase boundaries, with spacings near the meeting point down to $0.0025$--$0.006$ in $Z_0$ and $0.001$--$0.003$ in $m_0^2/M^2$. On the cuts of \Cref{fig:Cuts,fig:Gap} the flows are followed to $k_{\rm IR}=3\times10^{-3}M$ and classified there, and flows that stop earlier are not shown. The spacing across the transitions is $0.0025$ in $m_0^2/M^2$ or $Z_0$, and $0.005$ on the cuts at $Z_0=1$.

The Julia solver solves the same truncation with the same initial conditions. There, $u$ is discretised on a uniform $\rho$ grid of 60 to 240 points and evolved with a conservative finite-volume scheme~\cite{Grossi:2019urj, Grossi:2021ksl, Koenigstein:2021syz, Ihssen:2022xkr} with the central flux of Kurganov and Tadmor~\cite{Kurganov:2000}. The kinetic functions $a$, $b$ and $h$ are cubic splines in $|p|$ on a momentum grid that is refined around $p=0$ and around the helix wave number. The refinement moves with $Q_0$ during the flow, so that the scale $|p-Q_0|\sim k$ on which the phonon lives stays resolved down to $k_{\rm IR}$. The expansion point $\rho_R$ follows $\rho_0$ with~\labelcref{eq:RhoR}. The functions $a$, $b$ and $h$ are advanced with a predictor--corrector step, and $u$ is integrated within each step with an implicit BDF method~\cite{Rackauckas:2017}. In this scheme, $\rho_0$ is the root of $u$ on the grid, and it converges linearly in the grid spacing. In $d=3$ the two codes agree along the helical trajectory of \Cref{fig:QLRO} to $10^{-4}$ in $Q_0$, to $1.4\%$ in $\rho_0$ and to $1.5\%$ in $\eta_C$, and the plateaus of $\eta_{\rm eff}/\eta_C$ agree to $0.5\%$.

\section{Systematics of the exponent}
\label{app:Systematics}

\begin{table}[t]
	\centering
	\setlength{\tabcolsep}{7.5pt}%
	\newlength{\SchemeColWidth}\settowidth{\SchemeColWidth}{$\tau=0.02$, $0.05$, $0.1$}%
	\begin{tabular}{c|c|c}
		\hline\hline
		\rule[-1.9ex]{0pt}{5.4ex}\makebox[\SchemeColWidth]{$(Z_0,m_0^2/M^2)$} & $\eta_{\rm eff}$ & $\eta_C$\\
		\hline
		\rule{0pt}{3.5ex}$(-1.5,-0.5)$ & 0.0136--0.0137 & 0.0136--0.0138\\[1ex]
		$(-1,-0.5)$ & 0.0282--0.0287 & 0.0278--0.0286\\[1ex]
		$(-0.5,-0.7)$ & 0.0380--0.0395 & 0.0380--0.0394\\[1ex]
		\rule[-1.9ex]{0pt}{0pt}$(-1,-1)$ & 0.0133--0.0135 & 0.0133--0.0135\\
		\hline\hline
	\end{tabular}
	\caption{Plateau of $\eta_{\rm eff}$ and $\eta_C$ for four helical points in $d=3$, over $5\times10^{-3}\lesssim k/M\lesssim3\times10^{-2}$.\hspace*{\fill}}
	\label{tab:QLRO2}
\end{table}
\begin{table}[t]
	\centering
	\setlength{\tabcolsep}{7.5pt}%
	\begin{tabular}{l|c|c}
		\hline\hline
		\rule[-1.9ex]{0pt}{5.4ex}scheme & $\eta_{\rm eff}$ & $\eta_C$\\
		\hline
		\rule{0pt}{3.5ex}reference & 0.0282--0.0287 & 0.0278--0.0286\\[1ex]
		$\tau=0.02$, $0.05$, $0.1$ & 0.0282--0.0287 & 0.0278--0.0286\\[1ex]
		order 4 of $r(x)$ & 0.0282--0.0287 & 0.0278--0.0286\\[1ex]
		$\epsilon_{\rm fl}=0.1$ & 0.0281--0.0286 & 0.0278--0.0286\\[1ex]
		$\epsilon_{\rm fl}=3\times10^{-3}$ & 0.0282--0.0287 & 0.0278--0.0286\\[1ex]
		39 $\rho$ points & 0.0283--0.0288 & 0.0279--0.0287\\[1ex]
		\rule[-1.9ex]{0pt}{0pt}79--639 $\rho$ points & 0.0282--0.0287 & 0.0278--0.0286\\
		\hline\hline
	\end{tabular}
	\caption{Dependence of the plateau on the numerical scheme at $(Z_0,m_0^2)=(-1,-0.5M^2)$, $d=3$. Each row changes one ingredient of the reference scheme (319 $\rho$ points, $\epsilon_{\rm fl}=10^{-2}$, $\rho_R=\rho_0$ instead of~\labelcref{eq:RhoR} with relaxation time $\tau$, shape function $r$ of order 8, 128 momentum nodes, on-shell projection), over $5\times10^{-3}\lesssim k/M\lesssim3\times10^{-2}$.\hspace*{\fill}}
	\label{tab:Scheme}
\end{table}

In this Appendix, we discuss the systematics of the agreement between $\eta_{\rm eff}$ and $\eta_C$ in \Cref{fig:QLRO}. To begin with, it is not specific to the reference point. The plateau for four helical points with $\eta_C$ between $0.013$ and $0.039$ is given in \Cref{tab:QLRO2}, and in all of them the two exponents agree within $3\%$. This includes the point $(-1,-M^2)$ deep in the ordered region, where $\rho_0\approx1.06M$ and the condensate decreases by only $3\%$ per decade in $k$.

The dependence of the plateau at the reference point on the numerical scheme is shown in \Cref{tab:Scheme}. None of the variations has a visible effect, and the plateau changes by at most $10^{-4}$, that is by less than $0.5\%$. We have varied the shape of the regulator, the eigenvalue floor by a factor of three to ten, the $\rho$ grid between 39 and 639 points, and the expansion point, which may lag behind $\rho_0$ according to~\labelcref{eq:RhoR}. The insensitivity to the $\rho$ grid and to the floor follows from the evolution of $\rho_0$ by the helix loop, see \Cref{app:Numerics}: the grid of $u$ decides between the branches, but $\rho_0$ is not read off from it. In the Julia solver, where $\rho_0$ is the root of $u$ on the grid, a grid with the spacing of our coarsest one or a floor of $\epsilon_{\rm fl}=3\times10^{-3}$ lowers $\eta_{\rm eff}$ by about $10\%$. Towards lower $k$, the plateau is limited by the momentum resolution of the kinetic functions, see \Cref{app:Numerics}.

In contrast, the on-shell projection is pivotal. In the Julia solver, projecting $a$ and $b$ instead from the two-point function on a constant background, $\Gamma^{(2)}_{\pi\pi}(p)-\Gamma^{(2)}_{\pi\pi}(0)=a(p)+\rho\,b(p)$, removes the phonon of the helix from the flow: $\rho_0$ saturates and $\eta_{\rm eff}\to0$, although $\eta_C$ is unchanged. In summary, $\eta_{\rm eff}$ and $\eta_C$ agree within $3\%$, independently of the numerical scheme, and the agreement rests on the on-shell projection, which keeps the phonon gapless.

\FloatBarrier

\bibliography{./ref-lib.bib,./lifschitz_extra.bib}

\end{document}